\documentclass[onecolumn,journal]{IEEEtran}
\ifCLASSINFOpdf
\else
\usepackage[dvips]{graphicx}
\fi
\usepackage{url}
\usepackage{graphicx}
\usepackage{amsmath,amssymb,amsthm,mathtools}
\usepackage{booktabs,array,multirow}
\usepackage{graphicx}
\usepackage{microtype}
\usepackage{palatino}
\usepackage[T1]{fontenc}
\usepackage[utf8]{inputenc} 
\usepackage{enumitem}
\usepackage{cite}
\usepackage[caption=false,font=small]{subfig}
\usepackage{colortbl}
\usepackage[svgnames]{xcolor}
\usepackage{tikz}
\usetikzlibrary{positioning, calc, fit, arrows.meta, decorations.pathreplacing, backgrounds, shapes.geometric}
\usepackage[hypertexnames=false]{hyperref}
\usepackage{adjustbox}
\usepackage{pgfplots}
\pgfplotsset{compat=1.17}
\usepackage{algorithm}
\usepackage{algpseudocode}
\usepackage[capitalize]{cleveref}


\crefname{appendix}{appendix}{appendices}
\Crefname{appendix}{Appendix}{Appendices}

\newcommand{\len}{0.04\textwidth}
\newtheorem{theorem}{Theorem}
\newtheorem{proposition}{Proposition}
\newtheorem{lemma}{Lemma}

\renewcommand{\Re}{\mathbb{R}}

\newcommand{\bC}{\mathbb{C}}

\newcommand{\cB}{\mathcal{B}}
\newcommand{\cF}{\mathcal{F}}
\newcommand{\cQ}{\mathcal{Q}}

\newcommand{\cE}{\mathcal{E}}
\newcommand{\cG}{\mathcal{G}}
\newcommand{\cU}{\mathcal{U}}
\newcommand{\cN}{\mathcal{N}}
\newcommand{\cD}{\mathcal{D}}
\newcommand{\cT}{\mathcal{T}}
\newcommand{\cI}{\mathrm{Id}}

\newcommand{\sD}{\mathsf{D}}
\newcommand{\adj}{\!\ast}

\newcommand{\A}{\mathbf{A}}
\newcommand{\B}{\mathbf{B}}

\newcommand{\K}{\mathbf{K}}
\newcommand{\W}{\mathbf{W}}
\newcommand{\M}{\mathbf{M}}

\newcommand{\N}{\mathbf{N}}
\newcommand{\D}{\mathbf{D}}
\newcommand{\I}{\mathbf{I}}

\newcommand{\e}{\boldsymbol{e}}
\newcommand{\x}{\boldsymbol{x}}
\renewcommand{\k}{\boldsymbol{k}}
\newcommand{\z}{\boldsymbol{z}}
\newcommand{\y}{\boldsymbol{y}}

\newcommand{\s}{\boldsymbol{s}}
\renewcommand{\a}{\boldsymbol{a}}
\renewcommand{\b}{\boldsymbol{b}}
\renewcommand{\d}{\boldsymbol{d}}
\renewcommand{\u}{\boldsymbol{u}}
\renewcommand{\r}{\boldsymbol{r}}
\renewcommand{\v}{\boldsymbol{v}}

\newcommand{\rw}{\mathrm{w}}

\newcommand{\Aop}{\mathbf{A}}

\newcommand{\zeros}{\boldsymbol{0}}
\newcommand{\xbar}{\bar{\x}}
\newcommand{\omegaa}{\boldsymbol{\omega}}

\newcommand{\feat}{\boldsymbol{f}}
\newcommand{\keytensor}{\mathcal{K}_{\mathrm{key}}}

\newcommand{\invset}{\mathcal{I}}
\newcommand{\affinity}{\widetilde{\omegaa}}

\newcommand{\cNt}{\mathcal{N}_\theta}
\newcommand{\EPS}{\boldsymbol{\varepsilon}}

\newcommand{\diag}{\operatorname{Diag}}
\newcommand{\prox}{\operatorname{prox}}
\DeclareMathOperator*{\argmin}{arg\,min}
\newcommand{\odiv}{\mathbin{\oslash}}
\newcommand{\omul}{\mathbin{\odot}}

\newcommand{\Tpgd}{\cT_{\mathrm{PGD}}}
\newcommand{\Thqs}{\cT_{\mathrm{HQS}}}
\newcommand{\Tdrs}{\cT_{\mathrm{DRS}}}

\renewcommand{\geq}{\geqslant}
\renewcommand{\leq}{\leqslant}

\newcommand{\ssdS}{DSG-SSD}
\newcommand{\ssdM}{Metro-SSD}

\setlist[itemize]{leftmargin=*,nosep,topsep=2pt}
\tikzset{img/.style={inner sep=0,anchor=center}}

\begin{document}
\bstctlcite{ssd-tip:full-author-names}
\title{Trainable Symmetric Stochastic Denoisers for Convergent Image Reconstruction}
\author{Trishit Mukherjee\textsuperscript{*}, Arghya Sinha\textsuperscript{*} and Kunal N. Chaudhury
\thanks{\textsuperscript{*} Equal contribution. T. Mukherjee, A. Sinha and K. N. Chaudhury are with the Indian Institute of Science.}}
\markboth{Submitted to IEEE Transactions on Image Processing}{Mukherjee \MakeLowercase{\textit{et al.}}: TSSDs}
\maketitle
\begin{abstract}
Deep denoisers can deliver high-quality reconstructions in iterative imaging methods, but establishing convergence of the resulting iterations remains challenging. Such guarantees typically require global properties such as nonexpansiveness, which are difficult to enforce for nonlinear denoisers. Linear denoisers offer a more tractable alternative, as their spectral properties can be analyzed and controlled directly, but often compromise with reconstruction quality due to limited expressive power. In this paper, we show that we can maintain the theoretical advantages of the linear denoisers without any compromise with the reconstruction quality. For this, we propose \ssdS{} and \ssdM{}, two trainable linear denoisers that differ in a normalization scheme. We show that using a DRUNet feature extractor and a multi-head attention predictor to predict affinity of the pixels of a given reference image, we can match or outperform existing state-of-the-art nonlinear baselines in iterative reconstructions.
\end{abstract}
\begin{IEEEkeywords}
image reconstruction, trainable denoisers, stochastic operators, Metropolis normalization, plug-and-play
\end{IEEEkeywords}

\section{Introduction}\label{sec:intro}

\IEEEPARstart{A}{} fundamental problem in computational imaging is recovering an unknown image $\bar{\x}\in\Re^{n}$ from degraded and noisy measurements, typically modeled as
\begin{equation}
	\y=\A\bar{\x}+\EPS,
	\label{eq:measurement-model}
\end{equation}
where $\y\in\Re^{m}$ is the observed data, $\A:\Re^n\to\Re^m$ denotes a known forward operator, and $\EPS$ represents measurement noise. This formulation is central to numerous inverse problems, including image deblurring, superresolution, magnetic resonance imaging, and computed tomography~\cite{elad_image_2023,bouman2022foundations}. Because the operator $\A$ is frequently ill-conditioned or rank-deficient, direct inversion of~\eqref{eq:measurement-model} is unstable. Robust reconstruction therefore requires integrating prior information about the structural properties of the target image. Classical model-based reconstruction frameworks introduce this prior by formulating the composite optimization problem:
\begin{equation}
	\min_{\x\in\Re^{n}} f(\x)+g(\x), \qquad f(\x)=\frac{1}{2}\|\A\x-\y\|_2^{2},
	\label{eq:variational-formulation}
\end{equation}
where the data-fidelity term $f$ enforces consistency with the observations, and the regularizer $g$ enforces certain prior information about the reconstruction. Problems of the form in~\eqref{eq:variational-formulation} are routinely solved using proximal algorithms, such as forward-backward splitting (FBS) or proximal gradient descent (PGD)~\cite{beck2017book}, half-quadratic splitting (HQS)~\cite{geman1995nonlinear}, Douglas--Rachford splitting (DRS)~\cite{eckstein1992douglas} and the alternating direction method of multipliers (ADMM)~\cite{bauschke2011convex}. For instance, the PGD iteration is given by:
\begin{equation}
	\label{eq:PGD}
	\x^{k+1} = \prox_{\gamma g} (\x^k - \gamma \nabla f(\x^k)),
\end{equation}
where the proximal operator is defined as:
\begin{equation}
	\label{eq:prox}
	\prox_{\gamma g}(\x) = \argmin_{\z \in \Re^n} \left( g(\z) + \frac{1}{2\gamma} \| \x - \z \|_2^2 \right).
\end{equation}
Under standard convexity and smoothness assumptions on $f$ and $g$~\cite{beck2017book}, the fixed points of~\eqref{eq:PGD} correspond to the minimizers of the objective in~\eqref{eq:variational-formulation}. However, this approach is limited by the regularizer $g$; mathematically simple, handcrafted regularizers often fail to capture the complex statistics of natural images~\cite{bouman2022foundations}.

\begin{figure*}[ht]
\centering    
\includegraphics[width=\linewidth]{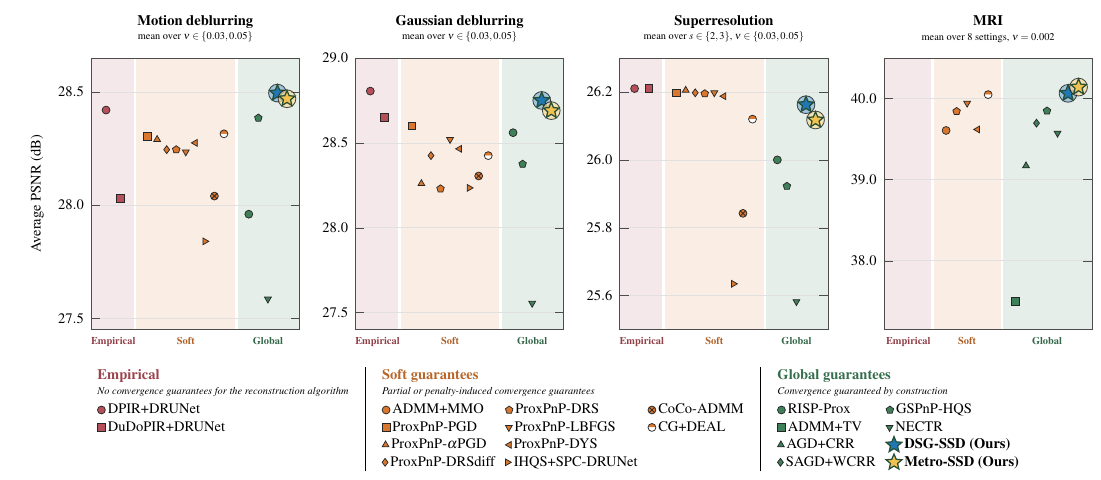}
\vspace{-2em}
\caption{Reconstruction PSNR by level of theoretical convergence
guarantee. The band panels show mean PSNR over the indicated settings.}
\label{fig:psnr_vs_guarantees}
\end{figure*}

\noindent\textbf{Denoiser-driven regularization.} To avoid manual regularizer design, Plug-and-Play (PnP) methods~\cite{sreehari2016plug,venkatakrishnan2013pnp} replace a proximal step with a denoiser $\cD$. For PnP-PGD, the update becomes:
\begin{equation*}
	\x_{k+1} = \cD(\x_k - \gamma\nabla f(\x_k)),
\end{equation*}
where $\cD:\Re^{n}\to\Re^{n}$ functions as an implicit image prior~\cite{zhang2017learning}. Regularization-by-Denoising (RED) instead uses the denoising residual $\x-\cD(\x)$ as a surrogate to define the regularization term explicitly~\cite{romano2017little,reehorst2019regularization}.

The primary advantage of PnP and RED methods is their \emph{modularity}: because the neural network is trained as a Gaussian denoiser independently of the forward operator, a single neural network can be deployed across various inverse problems and reused without task-specific retraining~\cite{zhang2022plug,hurault2022gradient,hurault_proximal_2022,goujon2023neural,goujon_learning_2024,wei2025learning,pourya2025dealing,renaud2026provably,sinha2026trainable}. 
In contrast, standard end-to-end models~\cite{liang_swinir_2021,guo_mambair_2025} are typically trained for a particular forward model. More recent approaches seek to incorporate similar forms of modularity and forward-model adaptability of PnP methods into end-to-end reconstruction architectures~\cite{terris2026reconstruct,potlapalli2023promptir,gossard2024training,yang2026restoring,cui2026starir}.

Despite their empirical success, using unconstrained off-the-shelf deep denoisers within iterative PnP or RED frameworks is inherently unreliable and often causes fixed-point iterations to diverge~\cite{terris2024equivariant,chavan_stabilizing_2025,sinha2026costa}. Furthermore, because these standard architectures are generally not proximable, classical objective-based optimization theory cannot be used to certify convergence. Many fixed-point analyses impose global conditions on the denoiser or the resulting update map, such as nonexpansiveness or averagedness~\cite{ryu2019plug,hertrich_convolutional_2021,pesquet_learning_2021,hurault_proximal_2022}. However, analytically evaluating or strictly bounding the exact global Lipschitz constant of a nonlinear deep denoiser remains computationally intractable~\cite{virmaux2018lipschitz}.

\noindent\textbf{Linear denoisers.} A more tractable route to convergence guarantees is to use linear denoisers, whose spectral properties can be characterized and controlled directly~\cite{sinha_2025_linear}. In particular, under a mild condition on the forward operator, symmetry, stochasticity, and channelwise primitivity are sufficient to guarantee convergence. Purely linear denoisers, however, have limited expressive power. The recent framework, NECTR~\cite{sinha2026trainable} combines linear aggregation with a neural network that predicts spatially adaptive weights. Within this framework, nonnegativity and stochasticity can be readily enforced through positive weights and normalization.

While the original NECTR construction provides a robust foundation for constructing linear denoisers by learning aggregation weights, its reconstruction performance still falls short of that of nonlinear baselines. In this work, we revisit the framework and demonstrate that, despite its substantially stronger structural constraints, it possesses sufficient expressive power to achieve reconstruction quality comparable to that of its nonlinear counterparts.



\noindent\textbf{Contributions.} Our contributions are as follows:
\begin{itemize}
    \item We develop a DRUNet-based multi-head attention architecture
    for learning spatially adaptive aggregation weights. By \emph{decoupling feature extraction from affinity computation}, the architecture enables feature reuse across shifts. At a fixed neighborhood size, it reduces peak training memory by approximately ninefold and accelerates denoising by over threefold compared with the previous UNet-based predictor, despite having more trainable parameters.
    \item We introduce Metropolis normalization
    \cite{xiao2005scheme,metropolis1953equation} as a complementary construction to DSG normalization~\cite{sreehari2016plug,sinha2026trainable}. By training through their respective normalizations, we obtain two symmetric stochastic denoisers, \ssdS{} and \ssdM{}. We establish global linear convergence of the resulting PnP-HQS and PnP-DRS iterations after fixing the reference, extending existing convergence results to multichannel images and complex-valued imaging settings.
    \item We demonstrate that linear denoisers with stringent structural constraints can achieve reconstruction quality competitive with state-of-the-art methods based on nonlinear denoisers and nonconvex regularization. Both variants outperform the evaluated baselines on motion deblurring and in average MRI PSNR, while remaining competitive on Gaussian deblurring and superresolution. Controlled comparisons demonstrate the benefits of the proposed architecture and matched normalization training.
\end{itemize}

\noindent\textbf{Organization.} \Cref{sec:background} reviews approaches to convergence in PnP and RED. \Cref{sec:metropolis} presents the denoiser architecture, normalization schemes, and training. \Cref{sec:reconstruction} describes the PnP algorithms and reference warm-up and establishes convergence guarantees. \Cref{sec:experiments} reports reconstruction results and convergence diagnostics. \Cref{sec:conclusion} concludes the paper. The appendix gives proofs of the main results.

\section{Convergence Frameworks}
\label{sec:background}

\begin{figure*}[ht]
\centering
\includegraphics[width=\textwidth]{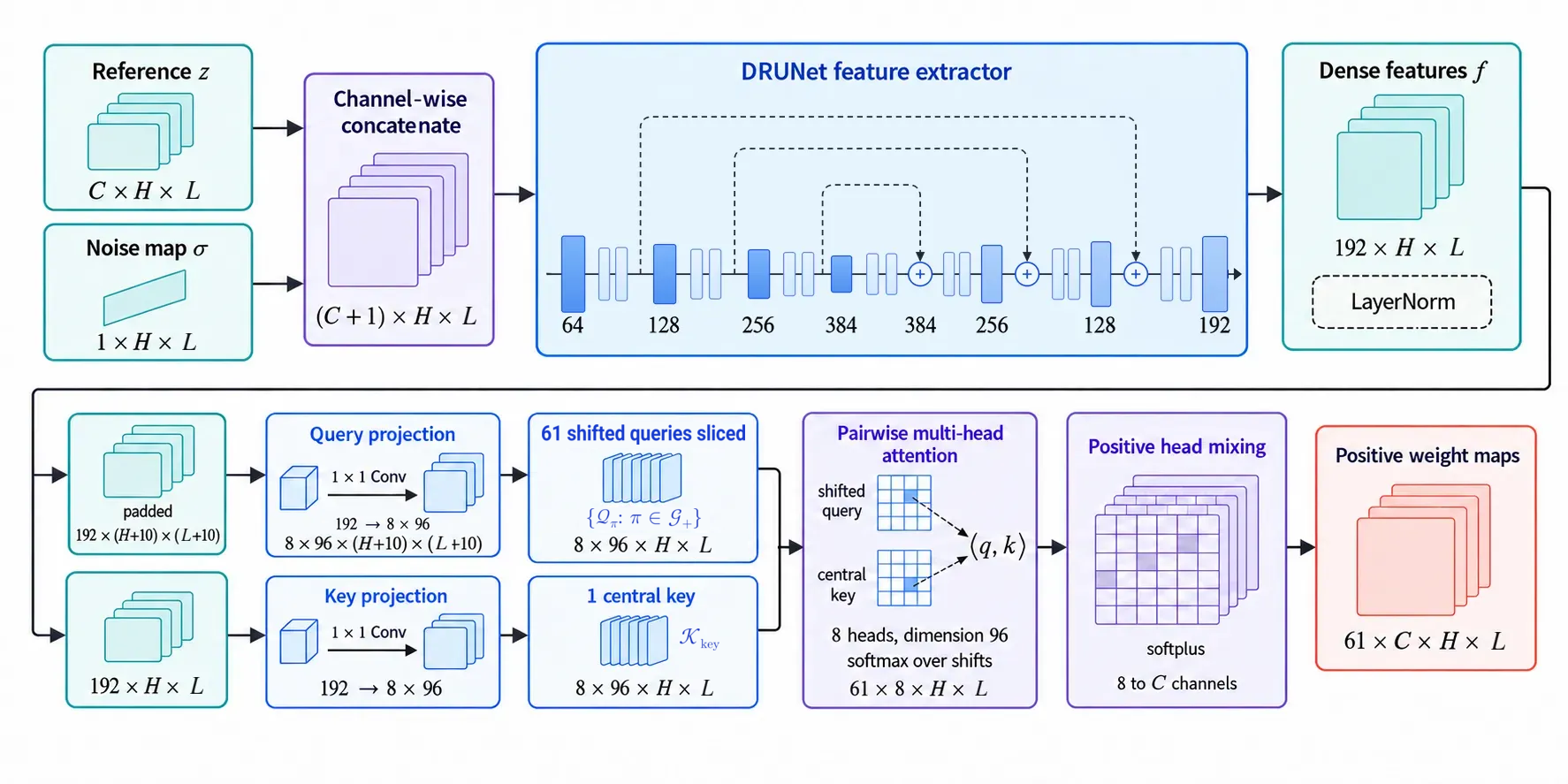}
\vspace{-3.5em}
\caption{The architecture of the weight predictor for the SSD. The DRUNet encodes the reference and noise map. Multi-head attention scores each shifted query tensor against the central key tensor. Positive head mixing converts the resulting affinity maps into channel-specific weight maps.}
\label{fig:arch}
\end{figure*}


PnP schemes use a denoiser $\cD$ in place of the regularizer's proximal step in PGD~\cite{ryu2019plug,hurault_proximal_2022}, HQS~\cite{zhang2022plug}, and DRS~\cite{ryu2019plug,hurault_proximal_2022}. Each algorithm iterates $\x_{k+1}=\cT(\x_k)$ with the corresponding update map
\begin{align}
\Tpgd^\cD &= \cD\circ(\cI-\gamma\nabla f),
  \label{eq:pnppgd}\\
\Thqs^\cD &= \cD\circ\prox_{\rho f},
  \label{eq:pnphqs}\\
\Tdrs^\cD &= (1-\beta)\cI
  +\beta(2\prox_{\mu f}-\cI)\circ(2\cD-\cI).
  \label{eq:pnpgenericdrs}
\end{align}
Here $\gamma,\rho,\mu>0$ and $\beta\in(0,1]$. RED gradient descent (RED-GD) uses the residual $\cI-\cD$ in the update~\cite{romano2017little}:
\begin{equation}
\cT_{\mathrm{RED\text{-}GD}}^\cD
  =\cI-\eta\bigl[\nabla f+\lambda(\cI-\cD)\bigr],
\label{eq:redgd}
\end{equation}
where $\eta,\lambda>0$. When the denoising residual is the gradient of a potential, RED-GD admits an objective-based interpretation~\cite{reehorst2019regularization}. For quadratic fidelity and $0<\gamma<2/\|\A\|_2^2$, the data-consistency factors are nonexpansive. Convergence of an iteration depends on the properties of the full update map $\cT$.

Convergence has been studied for several PnP and RED algorithms under different assumptions. For PnP-ADMM, Chan et al.~\cite{chan2017plug} establish fixed-point convergence for bounded denoisers under a continuation scheme, while Ryu et al.~\cite{ryu2019plug} analyze PnP-PGD and PnP-ADMM under Lipschitz conditions on the denoiser. Hurault et al. study PnP-HQS with gradient-step denoisers~\cite{hurault2022gradient} and PnP-PGD, its relaxed variant and PnP-DRS with proximal denoisers~\cite{hurault_proximal_2022,hurault_relaxed_2023,hurault_convergent_2024}. Further ADMM formulations include CoCo-ADMM with cocoercive conservative denoisers~\cite{wei2025learning}. Beyond these splittings, Wu et al.~\cite{wu2024extrapolated} develop extrapolated Davis--Yin splitting, Tan et al.~\cite{tan2024provably} introduce proximal-denoiser-based quasi-Newton methods, and Suzuki et al.~\cite{suzuki_convergent_2026} establish theoretical conditions for the convergence of primal-dual splitting. For RED, convergence analyses include gradient-based reconstruction with learned potentials and backtracking~\cite{cohen2021has}, as well as fixed-point projection in RED-PRO~\cite{cohen_regularization_2021}. \Cref{fig:psnr_vs_guarantees} compares reconstruction PSNR across
methods grouped by their theoretical convergence guarantees.

Broadly, convergence for PnP and RED can be obtained by relating the denoiser to a potential function or by controlling the update map directly through fixed-point theory. We review these two approaches below, starting with methods that admit a variational interpretation.

\subsection{Potential Methods}

Potential-based methods associate the denoiser with a regularization potential, allowing the reconstruction updates to be interpreted as optimization algorithms for an objective of the form~\eqref{eq:variational-formulation}. The potential may be parameterized explicitly or arise implicitly from structural constraints on the denoiser.
\begin{itemize}
    \item \textbf{Explicit Potentials: } One approach explicitly parameterizes a learnable scalar potential, either deriving a denoising operation from it or using it directly in a reconstruction objective. Examples include Input Convex Neural Networks (ICNNs)~\cite{cohen2021has,mukherjee2020learned,zhang2025rethinking} and other convex, non-convex, or quadratic potentials~\cite{hurault2022gradient,goujon2023neural,hurault_convergent_2023,goujon_learning_2024,shumaylov_weakly_2024,hong2025convergent,pourya2025dealing,renaud2026provably}. 
    For these formulations, convergence can be established using convex optimization theory~\cite{beck2017book} or, for nonconvex potentials, the Kurdyka--\L{}ojasiewicz framework~\cite{attouch2009convergence,attouch2013convergence} under the corresponding regularity and algorithmic assumptions.

    \item \textbf{Implicit Potentials:}
    A second approach constrains the denoiser so that it admits a proximal interpretation, thereby inducing a regularization potential. Proximability theorems characterize when such a potential exists~\cite{moreau1965proximite,gribonval_characterization_2020,yukawa_monotone_2025}. Sreehari et al.~\cite{sreehari2016plug} used Moreau's theorem~\cite{moreau1965proximite} to construct proximable denoisers using linear filters, whose denoising capacity is limited~\cite{sinha_2025_linear}. Gribonval's framework~\cite{gribonval_characterization_2020} also supports nonlinear proximal denoisers~\cite{hurault_proximal_2022,wei2025learning} enabling convergence analysis through the induced objective~\cite{hurault_relaxed_2023,hurault_convergent_2024,tan2024provably,wu2024extrapolated}. 
\end{itemize}
    

\begin{figure*}[t]
    \centering
\includegraphics[width=\textwidth]{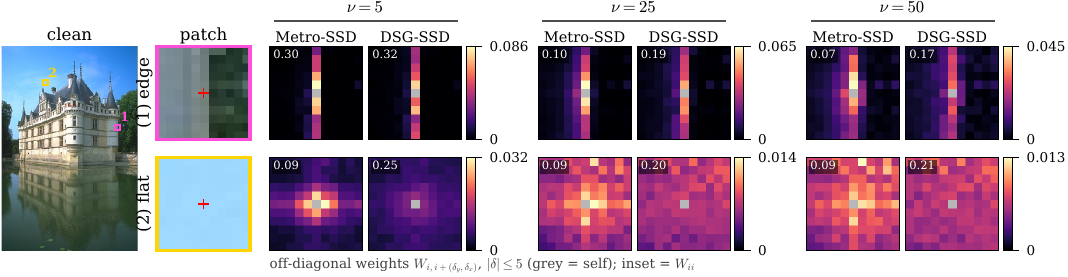}
\vspace{-2em}
\caption{Local aggregation weights of \ssdM{} and \ssdS{} at an edge pixel and a pixel in a flat region. For each noise level $\nu/255$, the denoiser is constructed using the noisy image as its reference. Each stencil is obtained by applying the fixed-reference denoiser to an impulse at the selected pixel. The displayed weights are averaged across color channels. The center pixel is masked in gray, and its self-weight is reported in the inset. Color scales are shared between the two denoisers for each pixel and noise level.}
\label{fig:affinity_stencils}
\end{figure*}

\subsection{Operator Theoretic Methods}
The second paradigm models PnP algorithms as discrete nonlinear dynamical systems~\cite{chan2017plug,ryu2019plug}, analyzing their stability through fixed-point operator theory~\cite{bauschke2011convex}. These methods control the update map through properties of the denoiser, such as averagedness or a Lipschitz bound, and can establish fixed-point convergence without identifying a global objective. 

\begin{itemize}
	\item \textbf{Architectural Constraints:} Several works strictly enforce global nonexpansivity at the network layer level. Techniques include spectral normalization, orthogonal weight matrices, Lipschitz-constrained activation functions, or related  properties~\cite{hertrich_convolutional_2021,tanielian2021approximating,ducotterd2024improving,nair2024averaged}. While these methods provide robust global guarantees, they significantly restrict the allowable network architectures and reduce modeling flexibility.
	
    \item \textbf{Constraints induced through Empirical Penalty:} To avoid the performance degradation caused by strict architectural limits, other approaches~\cite{ryu2019plug,pesquet_learning_2021,hurault_proximal_2022,wei2024learning,wei2025learning} adopt a softer regularization strategy. Instead of imposing global bounds by design, they encourage local Lipschitz continuity using penalty terms evaluated on finite training batches. Thus, this strategy suffers from a fundamental theoretical limitation: the constraint is only encouraged empirically over the training distribution. Consequently, the desired global bound remains uncertified, rendering it potentially unstable when encountering out-of-distribution data~\cite{nair2024averaged,goujon_learning_2024,sinha2026trainable}.
    \item \textbf{Trainable weighted aggregation:}
    The spectral properties of fixed linear denoisers provide another route to contractive reconstruction~\cite{ACK2023-contractivity,sinha_2025_linear}. Classical similarity filters use prescribed weights~\cite{buades2005non,tomasi1998bilateral,dabov2007image,milanfar2013tour}. NECTR~\cite{sinha2026trainable} showed that these weights can be predicted using a trained neural network and the resulting aggregation be used to yield reconstructions that are competitive with established convergent baselines. In this approach, the structural guarantees are imposed on the aggregation operator rather than the nonlinear predictor. Consequently, the predictor can exploit expressive neural architectures without requiring layerwise Lipschitz constraints or Jacobian regularization to ensure the desired properties of the fixed-reference denoiser. Our work is based on this principle whose construction is explained in the following sections.
\end{itemize}

\section{Trainable Symmetric Stochastic Denoisers}\label{sec:metropolis}



Let $\Omega=\mathbb Z_H\times\mathbb Z_L$ be the periodic image lattice, with $H$ rows and $L$ columns. A permutation $\pi$ is a bijection from $\Omega$ onto itself. Its pullback $P_\pi$ reindexes an image $\x$ according to $(P_\pi\x)(i)=\x(\pi^{-1}(i))$. Since reindexing preserves the inner product, its adjoint is the inverse shift, $P_\pi^{\ast}=P_{\pi^{-1}}$.

\begin{algorithm}[t]
\caption{Symmetric stochastic denoising}
\label{alg:denoise}
\begin{algorithmic}[1]
\Require Image $\x$, reference $\z$, predictor $\cN_\theta$, noise level $\sigma$
\State $\{\k_\pi(\z):\pi\in\cG_+\}\gets\cN_\theta(\z,\sigma);\ \d\gets\cB(\e;\k(\z))$.
\State $\omegaa_{\pi_{\mathrm{id}}}(\z)\gets\k_{\pi_{\mathrm{id}}}(\z)\oslash\d$; $\r\gets\omegaa_{\pi_{\mathrm{id}}}(\z)$; $\v\gets\omegaa_{\pi_{\mathrm{id}}}(\z)\omul\x$.
\For{$\pi\in\invset_+$}
  \State Compute $\omegaa_\pi(\z)$ from~\eqref{eq:dsg-normalization} for DSG, or~\eqref{eq:metro-normalization} for Metro.
  \State $\r\gets\r+\omegaa_\pi(\z)+P_\pi^{\ast}\omegaa_\pi(\z)$.
  \State $\v\gets\v+\omegaa_\pi(\z)\omul P_\pi\x
  +P_\pi^{\ast}(\omegaa_\pi(\z)\omul\x)$.
\EndFor
\State $\alpha\gets\|\r\|_\infty^{-1}$ for DSG, or $1$ for Metro.
\State \Return $\alpha\v+(\e-\alpha\r)\omul\x$.
\end{algorithmic}
\end{algorithm}

We use cyclic translations as permutations. Each translation shifts every pixel by the same row and column offsets, wrapping around the image boundaries. Its inverse uses the opposite offsets. For an integer radius $R\geq 1$ with $2R<\min\{H,L\}$, let $\cG_{\mathrm{full}}$ contain all cyclic translations with integer offsets from $-R$ to $R$ along each axis. The identity $\pi_{\mathrm{id}}$ is the zero shift and the only self-inverse translation in this family. Choose one representative from each non-identity inverse pair to form $\invset_+$, and define
\begin{gather}
\invset_-:=\{\pi^{-1}:\pi\in\invset_+\},
\qquad \cG_+:=\{\pi_{\mathrm{id}}\}\cup\invset_+,
\notag\\
\cG_{\mathrm{full}}=\{\pi_{\mathrm{id}}\}
  \mathbin{\dot\cup}\invset_+\mathbin{\dot\cup}\invset_-.
\label{eq:inverse-partition}
\end{gather}
The dot denotes a disjoint union. The predictor is evaluated only on $\cG_+$, so for a reference $\z$, the neural predictor generates
\begin{equation}
 J=|\cG_+|=1+\frac{|\cG_{\mathrm{full}}|-1}{2}
   =2R^2+2R+1,
 \label{eq:inverse-count}
\end{equation}
positive weight maps $\k_\pi(\z)$. Let $\omul$ denote the pointwise multiplication. For any set of maps $\a=(\a_\pi)_{\pi\in\cG_+}$, define
\begin{equation}
\cB(\x;\a)
= \a_{\pi_{\mathrm{id}}}\omul\x +\sum_{\pi\in\invset_+}
  \left[\a_\pi\omul P_\pi\x+P_\pi^{\ast}(\a_\pi\omul\x)\right].
\label{eq:pair-aggregation}
\end{equation}
The unnormalized operator and its degree image are
\begin{equation}
\K(\x;\z)=\cB(\x;\k(\z)),
\qquad \d=\K(\e;\z),
\label{eq:K}
\end{equation}
where $\e$ is the all-ones image. The identity contributes once. For each $\pi\in\invset_+$, the contribution of its inverse in $\invset_-$ uses the shifted weight $P_\pi^{\ast}\k_\pi(\z)$ from the same prediction. Pairing enforces the symmetry of $\K$, independently of the architecture used to predict the positive weights. This is the inverse consistency used in Algorithm~1 of NECTR, which then divided its weighted sum by its degree image pointwise to obtain a row-normalized denoiser, $\W(\x;\z) = \K(\x;\z) \odiv \d$, where $\odiv$ denotes pointwise division. For a multichannel image $\x=(\x_1,\ldots,\x_C)$, $\K(\cdot;\z)$ acts independently on each channel; we denote its restriction to channel $c$ by $\K_c(\cdot;\z)$.

\begin{proposition}[Aggregation properties~\cite{sinha2026trainable}]\label{prop:K}
For fixed $\z$ and positive weight maps, $\K(\cdot;\z)$ is linear, self-adjoint and positivity preserving. If the translations in $\cG_{\mathrm{full}}$ connect the lattice, then each channel block $\K_c$ of $\K(\cdot;\z)$ is primitive.
\end{proposition}

\subsection{Affinity Predictor}
\label{sec:architecture}

Accurate affinity prediction calls for rich image features and low cost per scored shift. A key design choice is to decouple feature extraction from the computation and aggregation of pairwise affinities into weight maps. This separation enables feature and projection reuse across shifts, reducing computational and memory costs during training and reconstruction. The shared predictor $\cNt$ illustrated in \Cref{fig:arch} extracts full-resolution features and jointly predicts $J$ positive spatial weight maps:
\begin{equation*}
 \cNt(\z;\sigma)=\bigl(\k_\pi(\z)\bigr)_{\pi\in\cG_+},
 \qquad \k_\pi(\z)\in\Re_{++}^{C\times H\times L}.
\end{equation*}
We suppress the dependence on $\sigma$ in $\k_\pi(\z)$. With $R=5$,~\eqref{eq:inverse-count} gives $J=61$ maps, which are aggregated using~\eqref{eq:pair-aggregation}.

\noindent\textbf{Feature Extractor.}
A DRUNet-based encoder--decoder~\cite{zhang2022plug} with widths $(64,128,256,384)$, two residual blocks per scale, ReLU activations, and skip connections maps the $C$-channel reference $\z$ and the spatially constant noise map $\sigma\mathbf{1}_{H\times L}$ to a full-resolution embedding:
\begin{equation}
 \feat=\cF([\z\mid\sigma\mathbf{1}_{H\times L}])\in\Re^{F\times H\times L},
 \qquad F=192.
\end{equation}
We apply LayerNorm across its feature channels~\cite{ba2016layer}. The embedding encodes multiscale context for comparing the reference with its translations. To support cyclic shifts, we form $\feat^{\mathrm{pad}}=\operatorname{pad}_R(\feat)$ by circularly padding the embedding to spatial size $(H+2R)\times(L+2R)$.

\noindent\textbf{Pairwise Multi-Head Attention.}
Two learned $1\times1$ convolutions, with kernels $\mathbf V_{\mathrm Q}$ and $\mathbf V_{\mathrm K}$, project the padded and unpadded embeddings:
\begin{align*}
 \cQ &= \operatorname{reshape}_{m,d}
          (\mathbf V_{\mathrm Q}\ast\feat^{\mathrm{pad}}),\\
 \keytensor &= \operatorname{reshape}_{m,d}
          (\mathbf V_{\mathrm K}\ast\feat).
\end{align*}
The query tensor $\cQ$ and key tensor $\keytensor$ have shapes $m\times d\times(H+2R)\times(L+2R)$ and $m\times d\times H\times L$, respectively, with $m=8$ heads and head dimension $d=96$. Inspired by query-key normalization~\cite{henry2020query}, we apply LayerNorm independently along the feature axis of each head.

For each $\pi\in\cG_+$, we take the $H\times L$ query window $\cQ_\pi=\operatorname{slice}_\pi(\cQ)$ at the offset corresponding to $P_\pi$. A scaled dot product with the shared central key tensor yields one score tensor for the entire shift~\cite{vaswani2017attention,wang2018nonlocal}:
\begin{equation}
 \boldsymbol{s}_\pi
 =\frac{1}{\sqrt d}\langle\cQ_\pi,\keytensor\rangle_d
 \in\Re^{m\times H\times L}.
\end{equation}
The inner product contracts the feature axis and preserves the head and spatial axes. We score one shift at a time, then stack the score tensors and normalize along the shift axis:
\begin{align*}
 \boldsymbol{s}
 &=\operatorname{stack}_{\pi\in\cG_+}(\boldsymbol{s}_\pi)
     \in\Re^{J\times m\times H\times L},\\
 \affinity
 &=\operatorname{softmax}_{J}(\boldsymbol{s})
     \in\Re_{++}^{J\times m\times H\times L}.
\end{align*}
The softmax is applied independently across shifts for each head and spatial location.

\noindent\textbf{Head Mixing.}
We mix the head-wise affinity maps into $C$ image channels using the learned coefficients $\mathbf V_{\mathrm O}\in\Re^{C\times m}$:
\begin{equation}
 \k_{\cG_+}(\z)
 =\affinity\times_{\mathrm{head}}\operatorname{softplus}(\mathbf V_{\mathrm O})
 \in\Re_{++}^{J\times C\times H\times L}.
\end{equation}
Here $\times_{\mathrm{head}}$ contracts the head axis with the same coefficients for all shifts and spatial locations. The slice at $\pi$ gives $\k_\pi(\z)$ in~\eqref{eq:K}. The softmax affinities and Softplus coefficients are strictly positive, so each channel-specific weight map satisfies the positivity requirement. \Cref{fig:affinity_stencils} illustrates how the affinities associated with a reference pixel are distributed across its local shift neighborhood. The learned stencils exhibit directional aggregation along image edges and more distributed aggregation in homogeneous regions, illustrating the spatial adaptivity retained by the fixed linear denoisers.

\begin{algorithm}[t]
\caption{PnP-HQS reconstruction}
\label{alg:hqs}
\begin{algorithmic}[1]
\Require Initial image $\x_0$, denoiser $\W$, warm-up length $Q\geq0$, fixed-reference iterations $N$ and algorithm params
\State $\z_\star\gets\x_0$.
\For{$k=0,\ldots,Q-1$}
  \State $\z_\star\gets\prox_{\rho_\rw f}(\x_k)$.
  \State $\x_{k+1}\gets\W(\z_\star;\z_\star)$ using $\sigma_\rw$.
\EndFor
\State Freeze $\z_\star$ and set $\W_{\!\star}\gets\W(\cdot\,;\z_\star)$ using $\sigma$.
\For{$k=Q,\ldots,Q+N-1$}
  \State $\x_{k+1}\gets\W_{\!\star}(\prox_{\rho f}(\x_k))$.
\EndFor
\State \Return $\x_{Q+N}$.
\end{algorithmic}
\end{algorithm}

\begin{algorithm}[t]
\caption{PnP-DRS reconstruction}
\label{alg:drs}
\begin{algorithmic}[1]
\Require Initial image $\x_0$, denoiser $\W$, warm-up length $Q\geq0$, and $N$ fixed-reference iterations and algorithm params
\State $(\u_0,\v_0,\b_0,\z_\star)\gets(\x_0,\x_0,0,\x_0)$.
\For{$k=0,\ldots,Q+N-1$}
  \State $\s_k\gets\v_k-\b_k$.
  \State If $k<Q$, set $(\z_\star,\tau,\widehat\sigma)\gets(\s_k,\mu_\rw,\sigma_\rw)$.
  \State If $k=Q$, set $(\tau,\widehat\sigma)\gets(\mu,\sigma)$ and cache $\W(\cdot\,;\z_\star)$.
  \State $\u_{k+1}\gets\tfrac12\bigl(\s_k+\W(\s_k;\z_\star)\bigr)$ using $\widehat\sigma$.
  \State $\r_{k+1}\gets2\beta\u_{k+1}+(1-2\beta)\v_k+\b_k$.
  \State $\v_{k+1}\gets\prox_{\tau f}(\r_{k+1})$, $\b_{k+1}\gets\r_{k+1}-\v_{k+1}$.
\EndFor
\State \Return $\u_{Q+N}$.
\end{algorithmic}
\end{algorithm}

\noindent\textbf{Efficiency.}
NECTR~\cite{sinha2026trainable} evaluates a learned pairwise projection for each scored shift. Owing to the architectural separation described above, we evaluate the DRUNet and query and key projections \emph{once per reference}. Shifted queries are views of the padded tensor, so scoring each shift requires only a query--key dot product along the feature axis. Softmax normalizes the stacked scores before positive head mixing. Gradients from all shift scores accumulate in the shared tensors before backpropagating through the projections and DRUNet. 

\Cref{tab:efficiency} compares the training and reconstruction (warm-up phase) costs of the different predictors and normalizations. Despite its larger parameter count, the attention predictor uses less peak memory and requires less time per optimizer step and denoiser call during training and reconstruction, respectively than both the predictors introduced in NECTR~\cite{sinha2026trainable}.

\begin{table}[t]
\centering
\caption{Per-iteration costs for the NECTR predictors and the SSDs.}
\label{tab:efficiency}
\normalsize
\setlength{\tabcolsep}{6pt}
\begin{tabular}{lccrrrr}
\toprule
& & Params. & \multicolumn{2}{c}{Training}
& \multicolumn{2}{c}{Deblur / SR} \\
\cmidrule(lr){4-5}\cmidrule(lr){6-7}
Method & $R$ & (M) & ms/step & GiB & ms/call & GiB\\
\midrule
\rowcolor{orange!15} NECTR-light~\cite{sinha2026trainable} & 7 & 0.91  & 537.2 & 56.32 & 101.7 / 101.9 & 17.77 \\
\rowcolor{Lime!15} NECTR-UNet~\cite{sinha2026trainable} & 5 & 8.56  & 697.4 & 40.98 & 129.4 / 129.5 & 8.11 \\
\rowcolor{Cyan!15} NECTR-Attn & 5 & 13.02 & 419.0 & 4.61  & 38.12 / 38.08 & 0.90 \\
\rowcolor{Cyan!20} \ssdS{}    & 5 & 13.02 & 424.1 & 4.54  & 38.12 / 38.14 & 0.90 \\
\rowcolor{Cyan!30} \ssdM{}    & 5 & 13.02 & 449.7 & 5.00  & 37.48 / 37.46 & 0.90 \\
\bottomrule
\end{tabular}
\end{table}

\subsection{Stochastic Normalization}
\label{sec:norm_schemes}

The paired aggregation in~\eqref{eq:K} turns the predicted weight maps into a symmetric kernel. To simultaneously obtain stochasticity, we rescale its weights so that the total weight at each pixel is at most one, then assign any remaining weight to the pixel itself. We use two complementary schemes that differ in how they rescale the weights.

\begin{itemize}
\item \textbf{\ssdS{}.}
We use the normalization of Sreehari et al.~\cite{sreehari2016plug}, as in NECTR~\cite[Equation~17]{sinha2026trainable}. We first scale each interaction by the inverse square root of the degree at each endpoint, giving
\begin{equation} 
\omegaa_\pi(\z) = \d^{-1/2}\omul\k_\pi(\z)\omul P_\pi(\d^{-1/2}), \qquad \pi\in\cG_+,
\label{eq:dsg-normalization}
\end{equation}
where the powers act pointwise. Applying the paired aggregation on the scaled weight maps we get 
\begin{equation}
\K_{\mathrm S}(\x;\z)=\d^{-1/2}\omul\K(\d^{-1/2}\omul\x;\z).
 \label{eq:Ks}
\end{equation}
 The global factor $\alpha=\|\K_{\mathrm S}(\e;\z)\|_\infty^{-1}$ then makes the total weight at each pixel at most one. Adding the remaining weight to each pixel's own contribution gives
\begin{equation}
\W_{\mathrm S}(\x;\z)=\alpha\K_{\mathrm S}(\x;\z)
+\bigl(\e-\alpha\K_{\mathrm S}(\e;\z)\bigr)\omul\x.
\label{eq:sreehari}
\end{equation}
The resulting operator is self-adjoint, positivity preserving, and stochastic. The positive rescalings retain the connections and identity interactions, so each channel block $\W_{\mathrm S,c}$ is primitive under the connectivity condition of \Cref{prop:K}. If $\K(\cdot;\z)$ is positive semidefinite, then $\W_{\mathrm S}(\cdot;\z)$ is also positive semidefinite and is a proximity operator~\cite{moreau1965proximite}. The convergence results below also allow negative eigenvalues.

\item \textbf{\ssdM{}.}
The Metropolis rule~\cite{metropolis1953equation,xiao2005scheme} divides each interaction weight by the larger degree at its two endpoints. For a shift $\pi$, the endpoint degrees are aligned by $P_\pi$, so the normalized weight map is
\begin{equation} \omegaa_\pi(\z)=\k_\pi(\z)\oslash\max(\d,P_\pi\d), \qquad \pi\in\cG_+,
\label{eq:metro-normalization}
\end{equation}
where the maximum and division act pointwise. For the identity shift, the denominator is simply $\d$. We then apply the paired aggregation to the normalized maps,
\begin{equation}
 \K_{\mathrm M}(\x;\z)=\cB(\x;\omegaa(\z)).
 \label{eq:Km}
\end{equation}
Both directions in an inverse pair use the same normalized map, preserving symmetry. Since the denominator is at least the degree at either endpoint, the scaled weights incident to each pixel sum to at most one, giving $\K_{\mathrm M}(\e;\z)\leq\e$ pointwise. We assign the remaining weight to the pixel itself to obtain
\begin{equation}
 \W_{\mathrm M}(\x;\z)=\K_{\mathrm M}(\x;\z)
   +\bigl(\e-\K_{\mathrm M}(\e;\z)\bigr)\omul\x.
 \label{eq:metro}
\end{equation}
This pointwise correction keeps the operator symmetric and ensures $\W_{\mathrm M}(\e;\z)=\e$.
\end{itemize}

Both schemes return the original kernel when it is already symmetric and stochastic, and their different scalings can yield distinct denoisers from the same raw weights.

\begin{table}[ht]
\caption{Denoising performance on CBSD68 across noise levels $\nu/255$.}
\label{tab:cbsd68-denoise}
\centering
\normalsize
\setlength\tabcolsep{6pt}
\begin{tabular}{l|c|c|c|c|c}
\toprule
 & $\nu=5$ & $\nu=15$ & $\nu=25$ & $\nu=50$ & Avg \\
\midrule
Noisy & 34.15 & 24.61 & 20.17 & 14.15 & 23.27 \\
\cmidrule{1-6}
BM3D~\cite{dabov2007image} & 37.52 & 31.18 & 28.68 & 25.77 & 30.79 \\
CBM3D~\cite{dabov2007color} & --- & 33.44 & 30.69 & 27.35 & --- \\
DRUNet~\cite{zhang2022plug} & \textbf{40.65} & \textbf{34.30} & \textbf{31.68} & \textbf{28.49} & \textbf{33.78} \\
GSDRUNet~\cite{hurault2022gradient} & \underline{40.57} & \underline{34.24} & \underline{31.61} & \underline{28.41} & \underline{33.71} \\
ProxDRUNet~\cite{hurault_proximal_2022} & \textit{40.41} & 33.90 & 31.13 & 27.58 & 33.26 \\
SPCDRUNet~\cite{wei2024learning} & 40.38 & 34.04 & 31.38 & 28.09 & 33.47 \\
CoCoDRUNet~\cite{wei2025learning} & 40.10 & 33.82 & 31.15 & 27.86 & 33.23 \\
DEAL~\cite{pourya2025dealing} & 40.31 & 33.93 & 31.28 & 28.07 & 33.40 \\
\rowcolor{orange!15} NECTR-light~\cite{sinha2026trainable} & 39.71 & 33.50 & 30.79 & 27.39 & 32.85\\
\rowcolor{Lime!15} NECTR-UNet~\cite{sinha2026trainable} & 39.60 & 33.53 & 30.86 & 27.53 & 32.88 \\
\rowcolor{Lime!20} DSG-UNet & 39.92 & 33.74 & 31.05 & 27.56 & 33.07  \\
\rowcolor{Lime!25} Metro-UNet & 40.01 & 33.87 & 31.24 & 27.95 & 33.27 \\
\rowcolor{Cyan!15} NECTR-Attn & 40.26 & \textit{34.14} & \textit{31.55} & \textit{28.37} & \textit{33.58} \\
\rowcolor{Cyan!15} NECTR-Attn (symm) & 38.92 & 30.74 &  27.01 & 22.17 & 29.71 \\
\rowcolor{Cyan!20} DSG-SSD & 40.19 & 33.95 & 31.22 & 27.64 & 33.25 \\
\rowcolor{Cyan!30} Metro-SSD & 40.24 & 34.11 & 31.52 & 28.32 & 33.55 \\
\bottomrule
\end{tabular}
\end{table}

\begin{proposition}[Properties of \ssdM{}]\label{thm:main-result}
For a fixed reference and strictly positive weights, $\W_{\mathrm M}(\cdot;\z)$ is linear, self-adjoint, positivity preserving, and stochastic, with Euclidean operator norm one. If the translations in $\cG_{\mathrm{full}}$ connect the lattice, then each channel block $\W_{\mathrm M,c}$ is primitive.
\end{proposition}
These properties ensure that the denoiser is nonexpansive and, under the stated connectivity condition, preserves only channelwise constant images. As shown in \Cref{sec:reconstruction}, this structure leads to convergent reconstruction iterations when the forward operator satisfies a mild condition.

\noindent\textbf{Aggregation and caching.}
For either normalization, the first traversal in \Cref{alg:denoise} computes $\d$. In the second traversal each normalized shift contribution is used to accumulate the degree and the filtered image together. \ssdS{} then uses a global maximum of the scaled degrees, whereas \ssdM{} uses endpoint-wise degree comparisons and a pointwise correction. 
Once the reference and noise level are fixed, the normalized weights and diagonal correction can be cached.

\subsection{Denoiser Training}\label{sec:training}
Let $\W_\theta(\cdot;\z)$ denote either of the normalized operators~\eqref{eq:sreehari} or~\eqref{eq:metro}. Each variant is trained separately by minimizing
\begin{equation}
\ell(\theta)=\mathbb{E}_{\xbar,\sigma,\EPS}
\left[\|\W_\theta(\xbar+\EPS;\xbar+\EPS)-\xbar\|_2^2\right],
\end{equation}
where $\xbar\sim\sD$, $\sigma\sim
\cU[0,50/255]$ and $\EPS\sim\cN(\zeros,\sigma^2\I)$. Training backpropagates through the same normalization used during reconstruction. Following Zhang et al.~\cite{zhang2022plug}, we train with Adam~\cite{kingma2017adam} and batches of eight $128\times128$ patches from the dataset $\sD$ consisting of BSD400, DIV2K, WED, and Flickr2K~\cite{bsd500,radu2017ntire,ma2017waterloo,lim2017enhanced}. The cosine schedule runs for $510{,}000$ iterations, decreasing the learning rate from $10^{-4}$ to $5\times10^{-7}$. We validate and checkpoint on BSD32 every $30{,}000$ iterations. All experiments are conducted on an RTX PRO 6000 Max-Q.

\section{Convergent Image Reconstruction}
\label{sec:reconstruction}

\noindent\textbf{Reference Warm-Up.}
Both reconstruction algorithms first run for $Q$ iterations with an adaptive reference and then keep the final reference fixed. Unlike NECTR~\cite[Algorithm~2]{sinha2026trainable}, which takes the denoised iterate as the reference, we use the input to the denoiser. In PnP-HQS (\Cref{alg:hqs}), this is $\prox_{\rho_\rw f}(\x_k)$; in PnP-DRS (\Cref{alg:drs}), it is $\s_k=\v_k-\b_k$. If $Q=0$, we use $\z_\star=\x_0$. The proximal parameter and denoiser noise level may change after warm-up but remain fixed thereafter.

We write $\W=\W(\cdot;\z_\star)$ for the fixed-reference denoiser. For PnP-HQS (\Cref{alg:hqs}), the update map is $\Thqs^{\W}=\W\circ\prox_{\rho f}$ as in~\eqref{eq:pnphqs}.

For PnP-DRS (\Cref{alg:drs}), we use the half-averaged denoiser $(\cI+\W)/2$, whose reflection is $\W$. After the first fixed-reference update, we have $\r_k=\v_k+\b_k$ and $\s_k=(2\prox_{\mu f}-\cI)(\r_k)$. Substituting the denoising step into the update for $\r_{k+1}$ gives
\[
\r_{k+1}=(1-\beta)\r_k+\beta\W\s_k.
\]
Since $2\prox_{\mu f}-\cI$ is affine for quadratic data fidelity, applying it to both sides yields $\s_{k+1}=\Tdrs^{\W}(\s_k)$, where
\begin{equation}
\Tdrs^{\W}=(1-\beta)\cI+
\beta(2\prox_{\mu f}-\cI)\circ\W.
\label{eq:pnpdrs_half}
\end{equation}
This is precisely~\eqref{eq:pnpgenericdrs} with the half-averaged denoiser. The returned reconstruction is $\u_{Q+N}$. Since $\u_{k+1}=(\cI+\W)\s_k/2$ and $(\cI+\W)/2$ is firmly nonexpansive, linear convergence of $\s_k$ also implies linear convergence of the returned image sequence to $\u_\star=(\cI+\W)\s_\star/2$.

\noindent\textbf{Convergence Guarantees.}
We present the analysis on $\bC^n$ to include complex-valued imaging. The real case follows by the same argument. Let $\A:\bC^n\to\bC^m$ be a linear forward operator, $\A^{\adj}$ its adjoint, and $f(\x)=\tfrac12\|\A\x-\y\|_2^2$. The complex extension of the denoiser and the real-part projection used in MRI reconstruction are detailed in \Cref{app:proof-pnp}.

For either normalization, $\W=\bigoplus_{c=1}^{C}\W_c$ acts independently on each image channel. Under the connectivity condition of \Cref{prop:K}, every channel block is self-adjoint, stochastic, and primitive. By Perron--Frobenius theory, its eigenvalue $1$ is simple and the remaining eigenvalues lie in $(-1,1)$. Thus $\W$ has spectrum in $(-1,1]$ and its fixed space $\operatorname{Fix}(\W)=\ker(\cI-\W)$ is
\[
\cE:=\operatorname{Fix}(\W)
=\operatorname{span}_{\bC}\{\e_1,\ldots,\e_C\},
\]
where $\e_c$ is one on channel $c$ and zero elsewhere. For real images, the span is taken over $\mathbb R$. The restricted nullity condition~\cite{sinha_2025_linear} is
\begin{equation}
\cE\cap\ker\A=\{0\}.
\label{eq:restricted-nullity}
\end{equation}
This asks the measurements to distinguish the channelwise constants preserved by the denoiser. For a single channel, it reduces to $\A\e\ne0$. The following operator form of~\cite[Lemma~1]{sinha_2025_linear} gives strict contraction when two nonexpansive factors share no nonzero fixed direction.
\begin{lemma}[Product of self-adjoint operators]\label{lem:mn}
Let $\M$ and $\N$ be self-adjoint linear operators on a finite-dimensional real or complex inner product space, with spectra contained in $(-1,1]$. If $\operatorname{Fix}(\M)\cap\operatorname{Fix}(\N)=\{0\}$, then $\|\M\N\|_2<1$.
\end{lemma}
For quadratic fidelity, the linear data-consistency factors have fixed space $\ker\A$, so~\eqref{eq:restricted-nullity} is precisely the condition needed to apply the lemma.

\begin{table*}[t]
\caption{PSNR (dB) comparison on CBSD10 for motion deblurring, Gaussian deblurring ($s=1$), and superresolution ($s\in\{2,3\}$), at noise levels $\nu\in\{0.03,0.05\}$. The overall average weights each motion deblurring result by $2$ ($8$ kernels) and each Gaussian-kernel result by $1$ ($4$ kernels). Best scores are \textbf{bold}, second best \underline{underlined}, and third best \textnormal{\textit{italicized}}.}
\label{tab:cbsd10_reconstruction}
\small
\centering
\setlength{\tabcolsep}{4pt}
\begin{tabular}{l|c|c|c|c|c|c|c|c|c}
\toprule

\multicolumn{1}{l}{}
& \multicolumn{8}{c}{
    \includegraphics[width=\len]{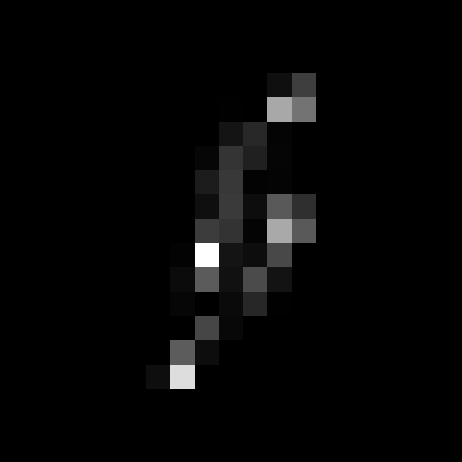}
    \includegraphics[width=\len]{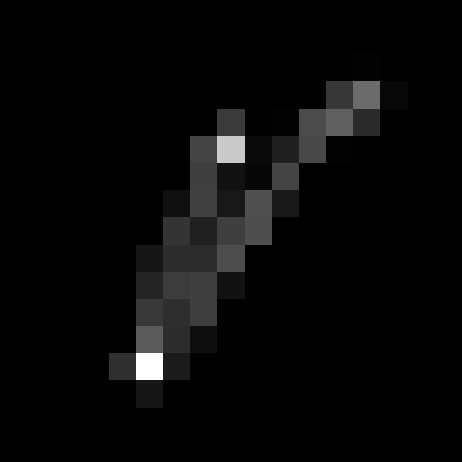}
    \includegraphics[width=\len]{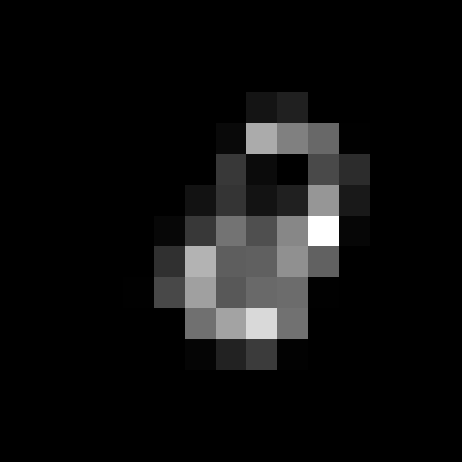}
    \includegraphics[width=\len]{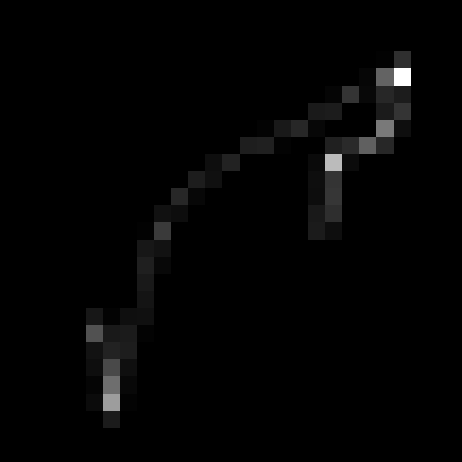}
    \includegraphics[width=\len]{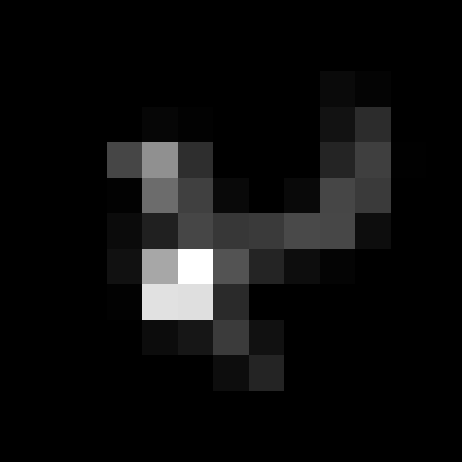}
    \includegraphics[width=\len]{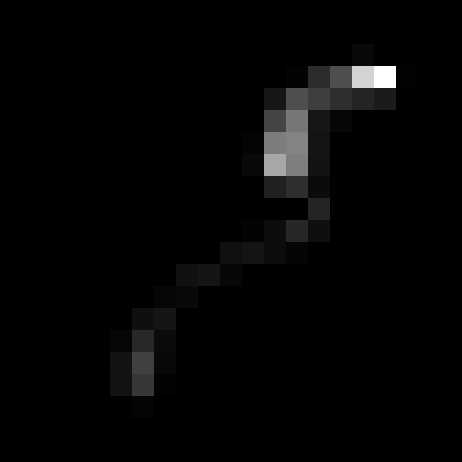}
    \includegraphics[width=\len]{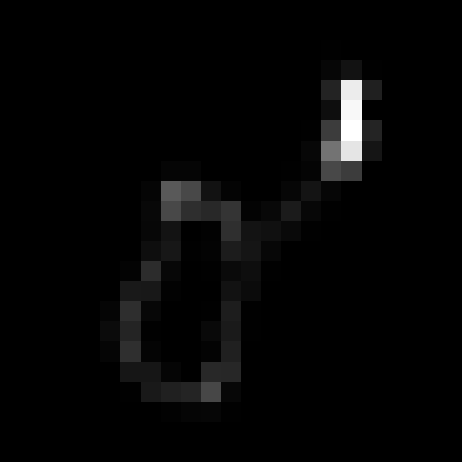}
    \includegraphics[width=\len]{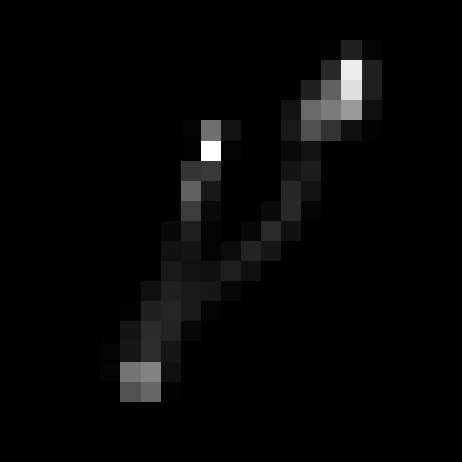}
    \includegraphics[width=\len]{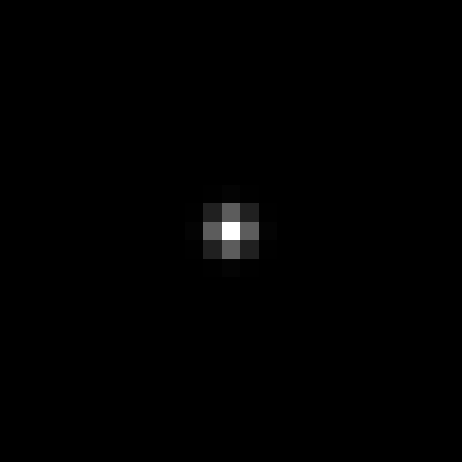}
    \includegraphics[width=\len]{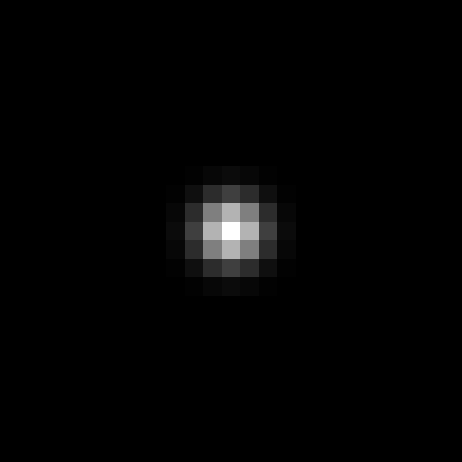}
    \includegraphics[width=\len]{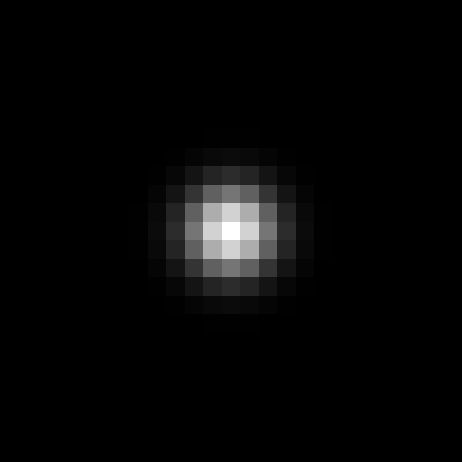}
    \includegraphics[width=\len]{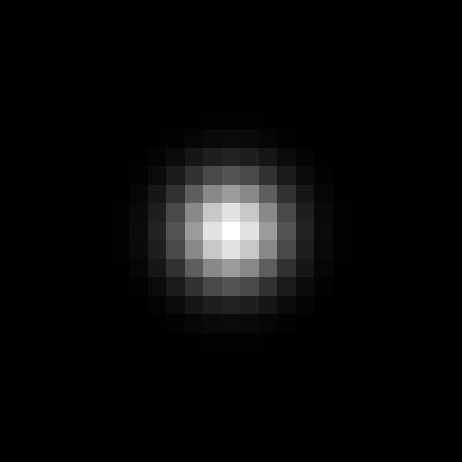}
}
& \multicolumn{1}{c}{} \\

\multicolumn{1}{l}{}
& \multicolumn{4}{c}{Deblurring}
& \multicolumn{4}{c}{Superresolution}
& \multicolumn{1}{c}{} \\
\cmidrule(lr){2-5}
\cmidrule(lr){6-9}

\multicolumn{1}{l}{\multirow{2}{*}{Method}}
& \multicolumn{2}{c}{Motion}
& \multicolumn{2}{c}{Gaussian}
& \multicolumn{2}{c}{$s=2$}
& \multicolumn{2}{c}{$s=3$}
& \multicolumn{1}{c}{\multirow{2}{*}{Avg}} \\
\cmidrule(lr){2-3}
\cmidrule(lr){4-5}
\cmidrule(lr){6-7}
\cmidrule(lr){8-9}

\multicolumn{1}{l}{}
& \multicolumn{1}{c}{$\nu=0.03$}
& \multicolumn{1}{c}{$\nu=0.05$}
& \multicolumn{1}{c}{$\nu=0.03$}
& \multicolumn{1}{c}{$\nu=0.05$}
& \multicolumn{1}{c}{$\nu=0.03$}
& \multicolumn{1}{c}{$\nu=0.05$}
& \multicolumn{1}{c}{$\nu=0.03$}
& \multicolumn{1}{c}{$\nu=0.05$}
& \multicolumn{1}{c}{} \\
\midrule

Blurry / Bicubic
& 19.92 & 19.13
& 24.49 & 22.67
& 23.74 & 22.49
& 22.28 & 21.32
& 21.51 \\
\cmidrule{1-10}

DPIR+DRUNet~\cite{zhang2022plug}
& 29.24 & \textit{27.60}
& \textbf{29.31} & \textbf{28.30}
& \underline{27.35} & \textbf{26.49}
& 25.87 & 25.13
& \textbf{27.61} \\

GSPnP-HQS~\cite{hurault2022gradient}
& \textit{29.25} & 27.52
& 28.99 & 27.76
& 27.09 & 26.12
& 25.82 & 24.66
& 27.40 \\

ProxPnP-PGD~\cite{hurault_proximal_2022}
& 29.08 & 27.53
& 29.18 & 28.02
& 27.32 & \underline{26.46}
& 25.87 & 25.14 & \textit{27.52} \\

ProxPnP-$\alpha$PGD~\cite{hurault_relaxed_2023}
& 29.12 & 27.46
& 28.97 & 27.55
& \textit{27.34} & 26.34
& \textbf{25.95} & \underline{25.19}
& 27.45 \\

ProxPnP-DRSdiff~\cite{hurault_proximal_2022}
& 29.00 & 27.49 
& 29.05 & 27.80 
& 27.31 & \textit{26.44} 
& 25.87 & \textit{25.17} 
&  27.46 \\

ProxPnP-DRS~\cite{hurault_convergent_2024}
& 29.01 & 27.48
& 28.75 & 27.71
& 27.31 & \textit{26.44}
& 25.87 & 25.16
&  27.42 \\

ProxPnP-LBFGS~\cite{tan2024provably}
& 29.04 & 27.43
& 29.02 & 28.02
& 27.30 & 26.36
& \underline{25.94} & \underline{25.19}
& 27.48 \\

ProxPnP-DYS~\cite{wu2024extrapolated}
& 29.07 & 27.48
& 28.99 & 27.94
& 27.31 & 26.43
& 25.87 & 25.14
& 27.48 \\

IHQS+SPC-DRUNet~\cite{wei2024learning}
& 28.54 & 27.14
& 28.61 & 27.86
& 26.61 & 25.98
& 25.22 & 24.73
& 27.04 \\

CoCo-ADMM~\cite{wei2025learning}
& 28.75 & 27.33
& 28.94 & 27.67
& 26.94 & 26.19
& 25.37 & 24.87
& 27.21 \\

CG+DEAL~\cite{pourya2025dealing}
& 29.12 & 27.51
& 28.97 & 27.88
& 27.22 & 26.33
& \textit{25.88} & 25.05
& 27.46 \\

RISP-Prox~\cite{renaud2026provably}
& 28.75 & 27.17
& 29.07 & 28.05
& 27.16 & 26.28
& 25.72 & 24.84
& 27.30 \\

DuDoPIR+DRUNet~\cite{du2026dudo}
& 28.83 & 27.23
& 29.17 & 28.13
& 27.28 & \textbf{26.49} 
& 25.85 & \textbf{25.22}
& 27.43 \\

\rowcolor{orange!15}
HQS+NECTR~\cite{sinha2026trainable}
& 28.40 & 26.77
& 28.20 & 26.91
& 26.77 & 25.86
& 25.21 & 24.49
& 26.78 \\

\rowcolor{Lime!15} HQS+DSG-UNet & 29.05 & 27.51 & 29.05 & 28.01 & 27.18 & 26.24 & 25.62 & 24.80 & 27.40 \\
\rowcolor{Lime!20} HQS+Metro-UNet & 29.01 & 27.40 & 28.83 & 27.66 & 27.14 & 26.14 & 25.59 & 24.75 & 27.29 \\


\rowcolor{Cyan!20}
HQS+\ssdS{}
& \textbf{29.28} & \textbf{27.71}
& \underline{29.29} & \underline{28.21}
& \textbf{27.39} & \textit{26.44}
& 25.86 & 24.96
& \textbf{27.61} \\ 

\rowcolor{Cyan!37}
HQS+\ssdM{}
& \underline{29.26} & \underline{27.68}
& \textit{29.22} & \textit{28.16}
& 27.31 & 26.38
& 25.81 & 24.97
& \underline{27.57} \\

\bottomrule
\end{tabular}
\end{table*}

\begin{theorem}[Contractive PnP maps]\label{thm:pnp}
Let $\W$ be either fixed-reference denoiser~\eqref{eq:sreehari} or~\eqref{eq:metro}, under the connectivity condition of \Cref{prop:K}. For quadratic data fidelity, each of the PnP-HQS map~\eqref{eq:pnphqs} and the PnP-DRS map~\eqref{eq:pnpdrs_half} is contractive for every $\rho,\mu>0$ and $\beta\in(0,1]$ if and only if~\eqref{eq:restricted-nullity} holds. Under this condition, each fixed-reference iteration converges globally at a linear rate to its unique fixed point.
\end{theorem}
The guarantee allows rank-deficient forward models and imposes no upper bound on the proximal parameters after any finite warm-up. The proofs are in \Cref{app:proof-pnp}.

Condition~\eqref{eq:restricted-nullity} holds for independent normalized blurring in each channel, including when followed by downsampling. For MRI, it holds if at least one sampled Fourier coefficient of a coil sensitivity is nonzero (in single-coil MRI with unit sensitivity, it suffices to sample DC). We verified $\A\e\ne0$ for the multicoil operators used in our experiments. 

\noindent\textbf{PnP-PGD and RED.}
The same condition supports gradient-based reconstruction through PnP contractivity and RED strong convexity. Write $\B=\A^{\adj}\A$. Under~\eqref{eq:restricted-nullity}, PnP-PGD is also contractive for $0<\gamma<2/\|\B\|_2$, since its linear part $\W(\cI-\gamma\B)$ satisfies \Cref{lem:mn}. For RED~\cite{romano2017little}, self-adjointness gives the quadratic regularizer $g_{\W}(\x)=\tfrac12\langle\x,(\cI-\W)\x\rangle$. The two Hessian terms have kernels $\ker\A$ and $\cE$ and are positive semidefinite, so~\eqref{eq:restricted-nullity} makes $\B+\lambda(\cI-\W)$ positive definite for every $\lambda>0$. Hence $f+\lambda g_{\W}$ is strongly convex~\cite{sinha2026strong}, and RED-GD converges linearly to its unique minimizer for $0<\eta<2/\|\B+\lambda(\cI-\W)\|_2$. The same strong convexity supports linear convergence of proximal RED variants under the corresponding step-size conditions~\cite{reehorst2019regularization}.


\section{Experiments}\label{sec:experiments}

\begin{figure*}[t]

	\centering
	\newcommand{\imgw}{0.135\linewidth}
	\newcommand{\capbox}[1]{\parbox[t][2.6em][t]{\linewidth}{\footnotesize\centering #1}}
	\begin{minipage}[t]{\imgw}
		\centering
		\includegraphics[width=\linewidth]{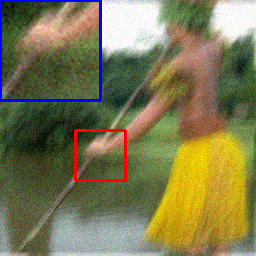}
		\par\noindent
		\capbox{blurry\\$20.52$~dB}
	\end{minipage}
	\hfill
	\begin{minipage}[t]{\imgw}
		\centering
		\includegraphics[width=\linewidth]{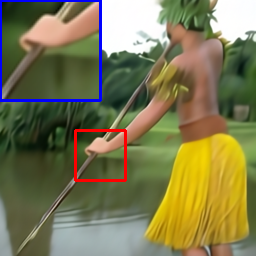}
	\par\noindent
	\capbox{ProxPnP-PGD\\$25.67$~dB}
	\end{minipage}
	\hfill
	\begin{minipage}[t]{\imgw}
		\centering
		\includegraphics[width=\linewidth]{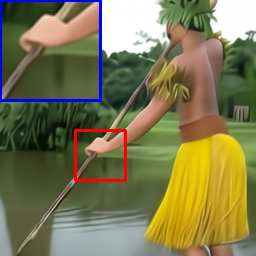}
		\par\noindent
		\capbox{GSPnP-HQS\\$25.95$~dB}
	\end{minipage}
	\hfill
	\begin{minipage}[t]{\imgw}
		\centering
		\includegraphics[width=\linewidth]{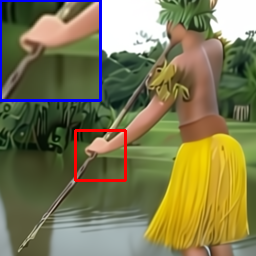}
		\par\noindent
		\capbox{DPIR\\$25.77$~dB}
	\end{minipage}
	\hfill
	\begin{minipage}[t]{\imgw}
		\centering
		\includegraphics[width=\linewidth]{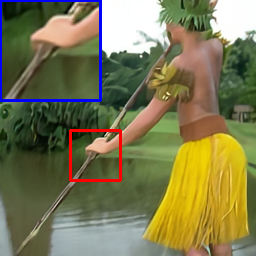}
		\par\noindent
		\capbox{\ssdS{}\\$26.20$~dB}
	\end{minipage}
    \hfill
	\begin{minipage}[t]{\imgw}
		\centering
		\includegraphics[width=\linewidth]{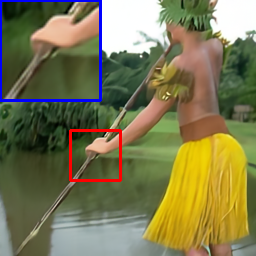}
		\par\noindent
		\capbox{\ssdM{}\\$26.19$~dB}
	\end{minipage}
    \hfill
    \begin{minipage}[t]{\imgw}
		\centering
		\includegraphics[width=\linewidth]{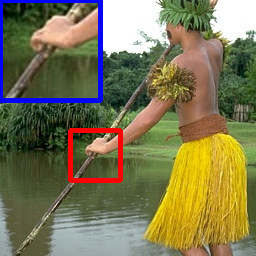}
		\par\noindent
		\capbox{clean}
	\end{minipage}
    \vspace{-1em}
    \caption{Motion deblurring of the ``man'' image  from CBSD68~\cite{bsd500} using kernel 2 at noise level $0.05$.}
	\label{fig:man_deblur}
\end{figure*}

\begin{figure*}[t]

    \centering
	\newcommand{\imgw}{0.135\linewidth}
	\newcommand{\capbox}[1]{\parbox[t][2.6em][t]{\linewidth}{\footnotesize\centering #1}}
    \begin{minipage}[t]{\imgw}
        \includegraphics[width=\linewidth]{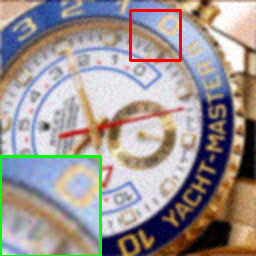}
        \par\noindent
        \capbox{bicubic\\$16.39$~dB}
    \end{minipage} 
    \hfill
    \begin{minipage}[t]{\imgw}
        \includegraphics[width=\linewidth]{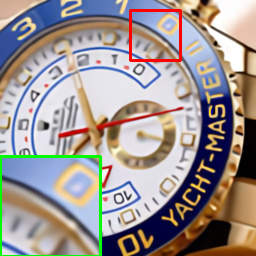}
        \par\noindent
        \capbox{ProxPnP-$\alpha$PGD\\$20.18$~dB}
    \end{minipage}
    \hfill
    \begin{minipage}[t]{\imgw}
        \includegraphics[width=\linewidth]{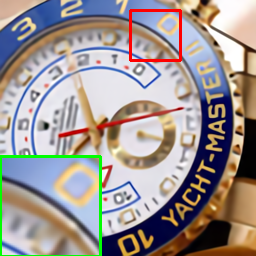}
        \par\noindent
        \capbox{DEAL\\$19.49$~dB}
    \end{minipage}
    \hfill
    \begin{minipage}[t]{\imgw}
        \includegraphics[width=\linewidth]{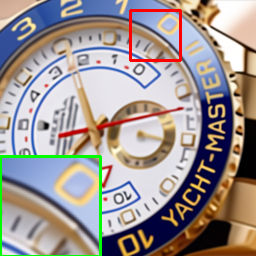}
        \par\noindent
        \capbox{DPIR\\$20.23$~dB}
    \end{minipage}
    \hfill
    \begin{minipage}[t]{\imgw}
        \includegraphics[width=\linewidth]{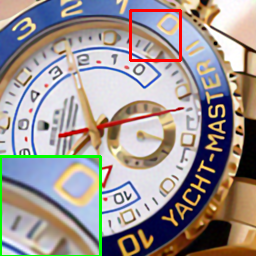}
        \par\noindent
        \capbox{\ssdS{}\\$20.46$ dB}
    \end{minipage}
    \begin{minipage}[t]{\imgw}
        \includegraphics[width=\linewidth]{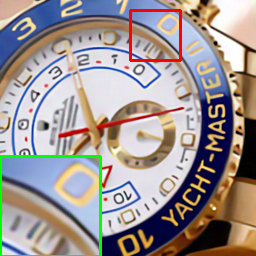}
        \par\noindent
        \capbox{\ssdM{}\\$20.51$~dB}
    \end{minipage}
    \hfill
    \begin{minipage}[t]{\imgw}   \includegraphics[width=\linewidth]{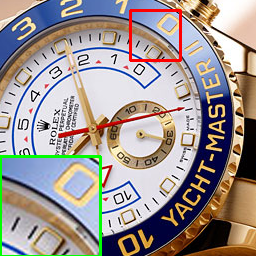}
        \par\noindent
        \capbox{clean}
    \end{minipage}
    \vspace{-1em}
    \caption{$2\times$ superresolution of ``watch'' image from General100~\cite{general100} with kernel 3 and noise level $\nu=0.03$.}
    \label{fig:watch_SR}
\end{figure*}

\begin{table}[t]
\centering
\setlength{\tabcolsep}{6pt}
\normalsize
\caption{PSNR (dB) comparison on the MRI dataset at noise level $\nu=0.002$.
Best results are \textbf{bold}, second best \underline{underlined}, and third best \textnormal{\textit{italicized}}.}
\label{tab:mri_final}
\begin{tabular}{l|c|c|c|c|c|c|c|c|c}
\toprule
\multicolumn{1}{l}{\multirow{2}{*}{Method}}
& \multicolumn{2}{c}{\shortstack{$2\times$\\single-coil}}
& \multicolumn{2}{c}{\shortstack{$4\times$\\single-coil}}
& \multicolumn{2}{c}{\shortstack{$4\times$\\multi-coil}}
& \multicolumn{2}{c}{\shortstack{$8\times$\\multi-coil}}
& \multicolumn{1}{c}{\multirow{2}{*}{Avg}} \\
\cmidrule(lr){2-3}
\cmidrule(lr){4-5}
\cmidrule(lr){6-7}
\cmidrule(lr){8-9}
\multicolumn{1}{l}{}
& \multicolumn{1}{c}{PD}
& \multicolumn{1}{c}{PDFS}
& \multicolumn{1}{c}{PD}
& \multicolumn{1}{c}{PDFS}
& \multicolumn{1}{c}{PD}
& \multicolumn{1}{c}{PDFS}
& \multicolumn{1}{c}{PD}
& \multicolumn{1}{c}{PDFS}
& \multicolumn{1}{c}{} \\
\midrule
Zero-fill ($\A^{\adj}\y$) & 35.87 & 36.59 & 29.95 & 32.01 & 30.26 & 32.26 & 26.26 & 29.52 & 31.59 \\
\cmidrule{1-10}
ADMM+TV~\cite{rudin1992nonlinear} & 41.69 & 39.28 & 35.14 & 34.49 & 40.70 & 39.02 & 34.83 & 34.85 & 37.50 \\
ADMM+MMO~\cite{pesquet_learning_2021} & 44.08 & 40.61 & 38.37 & 36.17 & 42.76 & 40.08 & 38.12 & 36.66 & 39.61 \\
GSPnP-HQS~\cite{hurault2022gradient} & 43.94 & 40.58 & 38.25 & 36.63 & 42.99 & 40.76 & 38.28 & \textit{37.35} & 39.85 \\
ProxPnP-DRS~\cite{hurault_convergent_2024} & 44.15 & \textit{40.80} & 38.47 & \textit{36.68} & 43.04 & \underline{40.85} & 37.93 & 36.81 & 39.84 \\
ProxPnP-LBFGS~\cite{tan2024provably} & 44.20 & 40.73 & \textit{38.73} & \textbf{36.70} & 42.76 & 40.66 & \textit{38.52} & 37.24 & 39.94 \\
ProxPnP-DYS~\cite{wu2024extrapolated} & 44.19 & 40.65 & 38.69 & 36.64 & 42.42 & 40.65 & 37.59 & 36.12 & 39.62 \\
AGD+CRR~\cite{goujon2023neural} & 43.62 & 40.36 & 37.19 & 35.73 & 41.88 & 40.05 & 37.68 & 36.85 & 39.17 \\
SAGD+WCRR~\cite{goujon_learning_2024} & 43.93 & 40.61 & 38.36 & 36.33 & 43.06 & 40.32 & 38.25 & 36.71 & 39.69 \\
CG+DEAL~\cite{pourya2025dealing} & \textit{44.22} & 40.66 & \textbf{39.19} & 36.55 & \underline{43.31} & 40.67 & \textbf{38.80} & 36.99 & \textit{40.05} \\
\rowcolor{orange!15} DRS+NECTR~\cite{sinha2026trainable} & 43.83 & 40.57 & 38.09 & 36.33 & 42.40 & 40.25 & 37.98 & 37.13 & 39.57 \\
\rowcolor{Cyan!20} DRS+\ssdS{} & \underline{44.40} & \underline{40.84} & 38.61 & \textit{36.68} & \textit{43.25} & \textit{40.83} & 38.51 & \underline{37.39} &  \underline{40.06} \\
\rowcolor{Cyan!30} DRS+\ssdM{} & \textbf{44.46} & \textbf{40.86} & \underline{38.88} & \underline{36.69}& \textbf{43.35} & \textbf{40.87} &  \underline{38.61} & \textbf{37.41} & \textbf{40.14} \\
\bottomrule
\end{tabular}
\end{table}

\begin{figure*}[t]

    \centering
	\newcommand{\imgw}{0.135\linewidth}
	\newcommand{\capbox}[1]{\parbox[t][2.6em][t]{\linewidth}{\footnotesize\centering #1}}
    \begin{minipage}[t]{\imgw}
        \includegraphics[width=\linewidth]{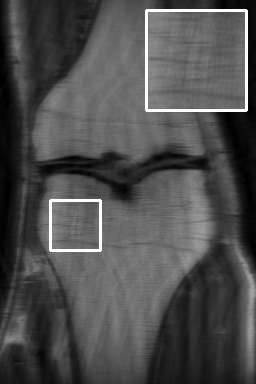}
        \par\noindent
        \capbox{zero-fill $(\A^{\adj}\y)$\\$29.19$~dB}
    \end{minipage}  
    \hfill
    \begin{minipage}[t]{\imgw}
        \includegraphics[width=\linewidth]{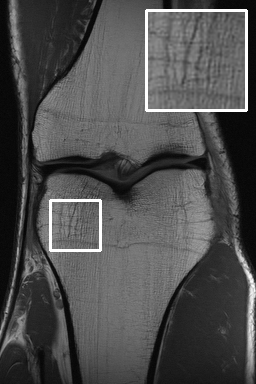}
        \par\noindent
        \capbox{ProxPnP-DRS\\$43.59$~dB}
    \end{minipage}
    \hfill
    \begin{minipage}[t]{\imgw}
        \includegraphics[width=\linewidth]{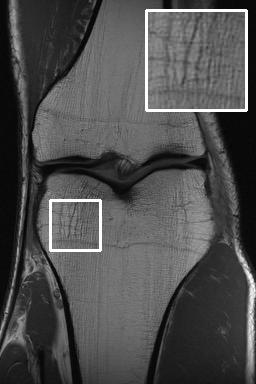}
        \par\noindent
        \capbox{GSPnP-HQS\\$43.48$~dB}
    \end{minipage}
    \hfill
    \begin{minipage}[t]{\imgw}
        \includegraphics[width=\linewidth]{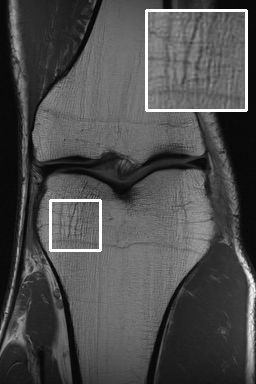}
        \par\noindent
        \capbox{DEAL\\$43.82$~dB}
    \end{minipage}
    \hfill
    \begin{minipage}[t]{\imgw}
        \includegraphics[width=\linewidth]{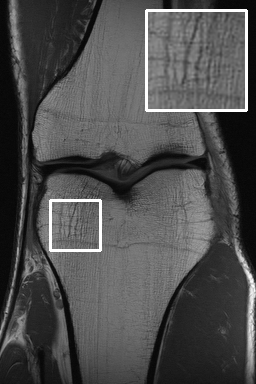}
        \par\noindent
        \capbox{\ssdS{}\\$43.91$~dB}
    \end{minipage}
    \hfill
    \begin{minipage}[t]{\imgw}
        \includegraphics[width=\linewidth]{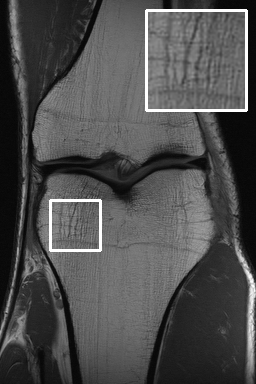}
        \par\noindent
        \capbox{\ssdM{}\\$43.96$~dB}
    \end{minipage}
    \hfill
    \begin{minipage}[t]{\imgw}    
    \includegraphics[width=\linewidth]{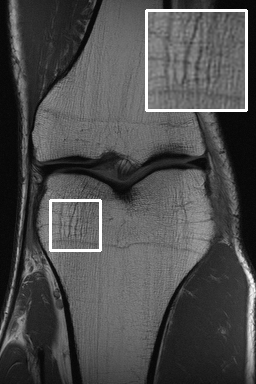}
        \par\noindent
        \capbox{clean}
    \end{minipage}
    \vspace{-1em}
    \caption{MRI reconstruction for the 4-fold multi-coil PD setting from FastMRI~\cite{goujon2023neural,knoll2020fastmri} with noise level $0.002$.}
    \label{fig:mri_pd_mc_4acc}
\end{figure*}

\noindent\textbf{Experimental setup.}
We evaluate \ssdS{} and \ssdM{} on deblurring, superresolution, and MRI. For deblurring and superresolution, we use PnP-HQS on CBSD10 following the setup of Hurault et al.~\cite{hurault2022gradient}. Motion deblurring uses $8$ blur kernels, while Gaussian deblurring and superresolution use $4$ isotropic Gaussian kernels with scale factors $s=1$ and $s\in\{2,3\}$. Both tasks use measurement-noise standard deviations $\nu\in\{0.03,0.05\}$. For MRI, we use PnP-DRS on proton-density (PD) and fat-suppressed proton-density (PDFS) images from the fastMRI-based~\cite{knoll2020fastmri} benchmark of Goujon et al.~\cite{goujon2023neural}. We use Cartesian Fourier sampling with acceleration $acc\in\{2,4,8\}$, center fraction $0.32/acc$, and noise standard deviation $\nu=0.002$. We reconstruct real-valued images from complex Fourier measurements. The MRI settings comprise $2\times$ and $4\times$ single-coil acquisitions and $4\times$ and $8\times$ multicoil acquisitions. The code is available at \url{https://github.com/trishitmg/SSD}.

We evaluate the methods under the same degradation settings for each task. The initial estimates are the blurred observation for deblurring, the bicubic interpolation for superresolution, and the zero-filled reconstruction for MRI. For \ssdS{} and \ssdM{}, we run $100$ iterations for deblurring and superresolution, including $30$ warm-up iterations, and $500$ iterations for MRI, including $200$ warm-up iterations. Further implementation details, reconstruction parameters, visual comparisons, and global convergence diagnostics are provided in the supplementary material.


\noindent\textbf{Baselines.} For a fair comparison, we adopt standard protocols and benchmark Metro-SSD and DSG-SSD against state-of-the-art PnP methods and learned regularization approaches under similar reconstruction settings. For this reason, we do not include diffusion and flow based methods.
This broad range of baselines includes  empirical methods such as DPIR~\cite{zhang2022plug}, DuDoPIR~\cite{du2026dudo} and several methods with convergence guarantees, including MMO~\cite{pesquet_learning_2021}, GSPnP~\cite{hurault2022gradient}, ProxPnP~\cite{hurault_proximal_2022,hurault_relaxed_2023,hurault_convergent_2024,tan2024provably,wu2024extrapolated}, (W)CRR~\cite{goujon2023neural,goujon_learning_2024}, DEAL~\cite{pourya2025dealing}, SPC-DRUNet~\cite{wei2024learning}, CoCo-ADMM~\cite{wei2025learning}, RISP~\cite{renaud2026provably}, and NECTR~\cite{sinha2026trainable}. 
Among these methods, MMO, ProxDRUNet, and SPC- and CoCo-DRUNets enforce the relevant constraints through training-time Jacobian regularization and DEAL enforces partial guarantees. Consequently, these constraints are not guaranteed to hold globally and may be violated by test-time iterates outside the training distribution~\cite{goujon_learning_2024,sinha2026trainable}, see \Cref{fig:psnr_vs_guarantees}.

\noindent\textbf{Reconstruction Quality.} 
We use the suffixes \textit{light}, \textit{UNet}, and \textit{Attn} to identify the weight predictors. NECTR variants use row normalization during training and DSG normalization for reconstruction. DSG and Metro variants are trained through DSG and Metropolis normalization, respectively. In the tables, \textcolor{orange}{orange}, \textcolor{Lime!75!Green}{lime}, and \textcolor{Cyan!75!blue}{cyan} indicate the lightweight, UNet, and attention-based predictors, respectively. 

\Cref{tab:cbsd68-denoise,tab:cbsd10_reconstruction} highlight the interplay between architecture and normalization. With the lightweight, UNet, and attention predictors, the NECTR variants achieve average denoising PSNRs of $32.85$, $32.88$, and $33.58$~dB, respectively. NECTR variants are trained with row normalization and use DSG normalization for reconstruction~\cite{sinha2026trainable}. In \Cref{tab:cbsd68-denoise}, NECTR-Attn (symm) additionally applies DSG normalization during denoising evaluation to illustrate the effect of this normalization mismatch.
This drop is also reflected in reconstruction: despite their different denoising performances, the three NECTR predictors yield similar reconstruction results in our experiments. We therefore report only NECTR-light for reconstruction. With matched normalization, DSG-UNet and Metro-UNet achieve reconstruction PSNRs of $27.40$ and $27.29$~dB, respectively, compared with $26.78$~dB for NECTR-light. The attention predictor further improves denoising PSNR by $0.18$ and $0.28$~dB and reconstruction PSNR by $0.21$ and $0.28$~dB, respectively, while requiring approximately \emph{one-ninth} of UNet's warm-up memory and \emph{one-third} of its denoiser-call time during the warm-up phase (\Cref{tab:efficiency}). Thus, the gains over NECTR arise from matched normalization and the expressive, efficient architecture motivated in \Cref{sec:metropolis}.

Against the broader set of PnP baselines, \ssdS{} and \ssdM{} achieve kernel-weighted average PSNRs of $\mathbf{27.61}$ and $\underline{27.57}$~dB on CBSD10, respectively, with \ssdS{} matching DPIR (\Cref{tab:cbsd10_reconstruction}). Both outperform all evaluated baselines on motion deblurring
and closely match DPIR on Gaussian deblurring, with average PSNR deficits of only $0.06$ and $0.12$~dB, respectively. For superresolution, \ssdS{} leads at $s=2$ and $\nu=0.03$, while stronger baselines prevail at $s=3$. 
\ssdS{} and \ssdM{} achieve average PSNRs of $\underline{40.06}$ and $\mathbf{40.14}$~dB, respectively, surpassing the strongest baseline, DEAL ($40.05$~dB, \Cref{tab:mri_final}). \Cref{fig:man_deblur,fig:watch_SR,fig:mri_pd_mc_4acc}
show representative reconstructions across the three tasks.

\begin{figure*}[t]
\centering
\newcommand{\imgw}{0.325\linewidth}
	\newcommand{\capbox}[1]{\parbox[t][2.6em][t]{\linewidth}{\footnotesize \centering #1}}
	\begin{minipage}[t]{\imgw}
		\centering
		\includegraphics[width=\linewidth]{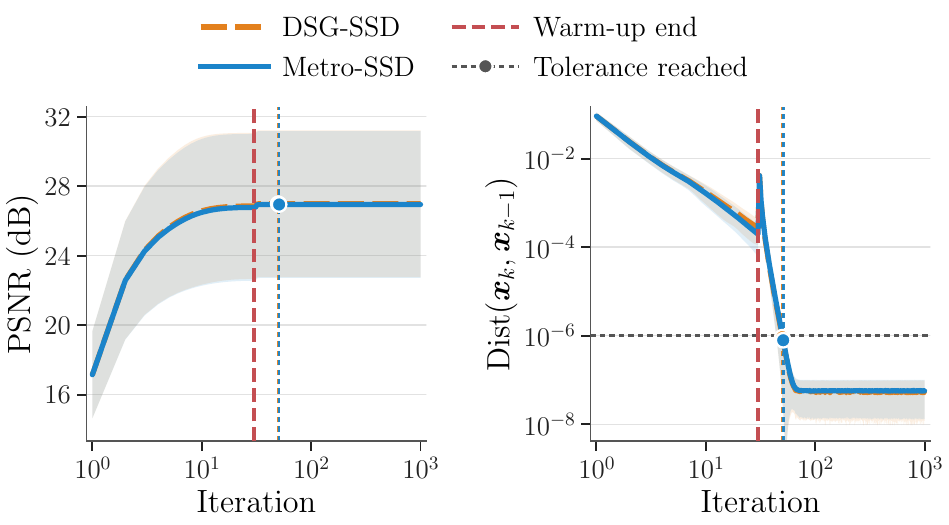}
		\par\vspace{-0.75em}\noindent
		\capbox{Deblurring}
	\end{minipage}
	\hfill
    \begin{minipage}[t]{\imgw}
		\centering
		\includegraphics[width=\linewidth]{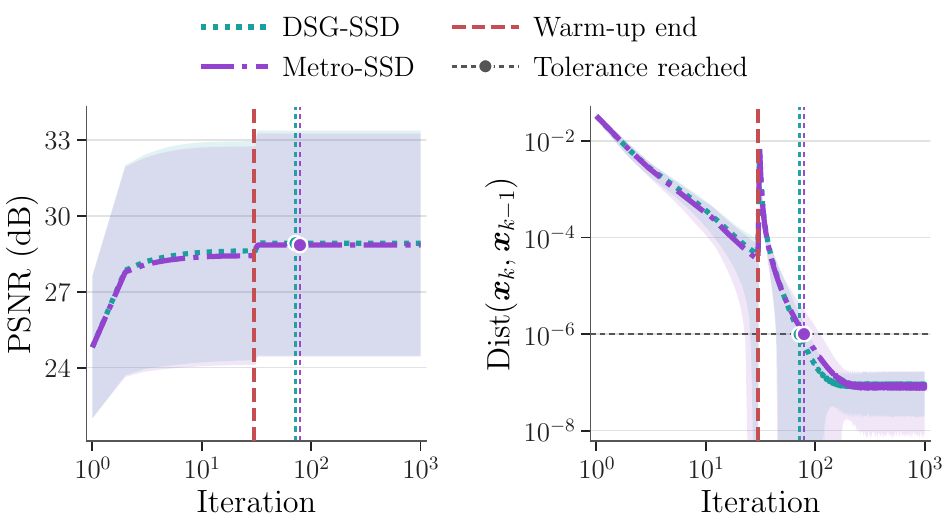}
		\par\vspace{-0.75em}\noindent
		\capbox{Superresolution}
	\end{minipage}
	\hfill
    \begin{minipage}[t]{\imgw}
		\centering
		\includegraphics[width=\linewidth]{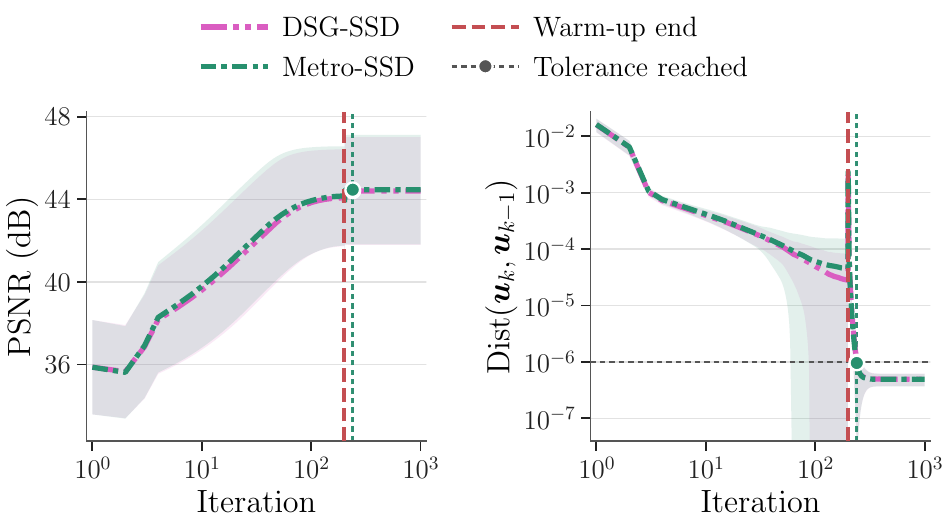}
		\par\vspace{-0.75em}\noindent
		\capbox{MRI}
	\end{minipage}
	\hfill
\vspace{-2.0em}
\caption{PSNR and successive-iterate differences for \ssdS{} and \ssdM{}. From left to right, PnP-HQS motion deblurring (kernel~4, $\nu=0.05$), PnP-HQS $2\times$ superresolution (kernel~1, $\nu=0.03$), and PnP-DRS for $2\times$ accelerated single-coil PD MRI ($\nu=0.002$). Warm-up lengths are $30$, $30$, and $200$. Bold curves and shaded bands indicate the mean and one standard deviation. The red dashed vertical line marks the end of warm-up, while the color-matched dashed lines indicate the first iteration at which the mean normalized successive-iterate difference falls below $10^{-6}$.}
\label{fig:psnr_norm_plots}
\end{figure*}

\noindent\textbf{Convergence Behavior.} 
\Cref{fig:psnr_norm_plots} shows PSNR and the normalized successive-iterate difference $\operatorname{Dist}(\x_k,\x_{k-1})=\|\x_k-\x_{k-1}\|_2/\sqrt{CHL}$ for both \ssdS{} and \ssdM{}. The examples use PnP-HQS for motion deblurring and $2\times$ superresolution, and PnP-DRS for $2\times$ accelerated single-coil PD MRI. After the reference is fixed, the PSNR curves stabilize and the mean normalized successive-iterate differences reach the tolerance threshold of $10^{-6}$, consistent with the contractive behavior established in \Cref{thm:pnp}. 

We further illustrate the practical consequence of contractivity in \Cref{fig:gc}. Across deblurring, superresolution, and MRI, the PSNR trajectories from widely different initializations approach a common value. This behavior is consistent with the theoretical guarantee of convergence to a unique fixed point for a common fixed reference. This empirically demonstrates that, for a fixed reference image, PnP-HQS and PnP-DRS with \ssdM{} converge to a unique fixed point independently of initialization. Similar guarantees also hold for the \ssdS{}.

\begin{figure*}[t]
\centering
\subfloat[Deblurring]{%
    \begin{minipage}[t]{.3\linewidth}
    \input{gc/deblur/deblur}
    \vspace{-2em}
    \end{minipage}
}
\hfill
\subfloat[Superresolution]{%
    \begin{minipage}[t]{.3\linewidth}
    \input{gc/SR/sr}
    \vspace{-2em}
    \end{minipage}
}
\hfill
    \subfloat[MRI]{%
    \begin{minipage}[t]{.375\linewidth}
    \input{gc/mri/mri}
    \vspace{-2em}
    \end{minipage}
}
\caption{\ssdM{} with a common fixed reference and different initializations. The deblurring and $2\times$ superresolution examples use the General100~\cite{general100} images \textit{lily} and \textit{watch}, kernels~8 and~1, respectively, and $\nu=0.03$. The MRI example uses a 2-fold accelerated single-coil PD image~\cite{goujon2023neural} with $\nu=0.002$.}
\label{fig:gc}
\end{figure*}



\section{Conclusion}\label{sec:conclusion}
We have shown that trainable linear denoisers can achieve reconstruction quality competitive with strong nonlinear denoisers and methods based on nonconvex regularization, despite the stringent structural constraints imposed for convergence. To this end, we developed \ssdS{} and \ssdM{}, which combine a DRUNet feature extractor and an attention-based weight predictor with symmetric, doubly stochastic aggregation. The shared architecture reuses features across shifts, enabling efficient training and evaluation. We trained the denoiser through the normalization used in reconstruction, yielding better performance. The two variants employ complementary DSG and Metropolis normalizations and yield globally linearly convergent PnP iterations once the reference is fixed, under the stated forward-model condition. Across the evaluated deblurring, superresolution, and MRI settings, they achieve similar PSNR and match or outperform state-of-the-art iterative reconstruction baselines.

\appendix
\crefalias{section}{appendix}
\crefalias{subsection}{appendix}

\subsection{Properties of the symmetric affinity operator}
\emph{Proof of \Cref{prop:K}.}
For fixed $\z$, put $\D_\pi=\diag(\k_\pi(\z))$. Each pair in~\eqref{eq:pair-aggregation} is $\D_\pi P_\pi+(\D_\pi P_\pi)^{\ast}$, hence self-adjoint. All terms are linear and have nonnegative entries, and the identity term gives a positive diagonal. Connected shifts make each channel block irreducible, while its positive diagonal makes it aperiodic. Each block is therefore primitive. \hfill \qed

\subsection{Properties of \ssdM{}}
\emph{Proof of \Cref{thm:main-result}.}
Fix $\z$ and write $\K=(k_{ij})$ for the matrix of $\K(\cdot;\z)$, with $d_i=\sum_j k_{ij}>0$.
The endpoint normalization~\eqref{eq:metro-normalization} gives
\begin{equation*}
 (\K_{\mathrm M})_{ij}=\frac{k_{ij}}{\max\{d_i,d_j\}},\qquad
 \sum_j(\K_{\mathrm M})_{ij}\leqslant\frac{\sum_j k_{ij}}{d_i}=1.
\end{equation*}
Thus $\K_{\mathrm M}$ is symmetric and nonnegative, and the diagonal correction in~\eqref{eq:metro} is nonnegative.
Consequently, $\W_{\mathrm M}$ is linear, self-adjoint, positivity preserving, and stochastic.
Symmetry and stochasticity give
$\|\W_{\mathrm M}\|_2=\rho(\W_{\mathrm M})=1$.
Positive rescaling and the nonnegative diagonal correction preserve all spatial connections and positive self-loops of $\K$.
Under connectivity, each channel block is therefore irreducible and aperiodic, hence primitive. \hfill \qed



\subsection{Convergence Proofs}\label{app:proof-pnp}
\emph{Complex extension of the denoiser.}
For a fixed reference, $\W$ has a real symmetric matrix. Acting with the same matrix on $\bC^n$ gives
\[
\W(\u+i\v)=\W\u+i\W\v,\qquad \u,\v\in\mathbb R^n.
\]
This extension remains self-adjoint, with unchanged spectrum and Euclidean operator norm.
The channelwise spectral characterization in \Cref{sec:reconstruction} therefore also holds over $\bC^n$: $\W$ is nonexpansive, with $\|\W\x\|_2=\|\x\|_2$ precisely when $\x\in\cE$.

\emph{Proof of \Cref{lem:mn}.}
The spectral theorem gives $\|\M\x\|_2\leqslant\|\x\|_2$, with equality precisely when $\M\x=\x$, since $1$ is the only possible eigenvalue of unit modulus.
The same holds for $\N$, so $\|\M\N\|_2\leqslant1$.
If equality held, compactness of the unit sphere would give a unit vector $\v$ with
\[
1=\|\M\N\v\|_2\leqslant\|\N\v\|_2\leqslant\|\v\|_2=1.
\]
Equality throughout forces $\N\v=\v$ and then $\M\v=\v$, contradicting the absence of a common nonzero fixed vector.
Thus $\|\M\N\|_2<1$. \hfill \qed

\emph{Proof of \Cref{thm:pnp}.}
For $\tau>0$, set \(R_\tau=(\cI+\tau\A^{\adj}\A)^{-1}, \b=\A^{\adj}\y\).
Then $\prox_{\tau f}(\x)=R_\tau\x+\tau R_\tau\b$.
On an eigenvector of $\A^{\adj}\A$ with eigenvalue $t\geqslant0$, the eigenvalues of $R_\tau$ and $2R_\tau-\cI$ are $(1+\tau t)^{-1}$ and $(1-\tau t)/(1+\tau t)$, respectively.
Both operators are self-adjoint, have spectra in $(-1,1]$, and have fixed space $\ker\A$.

The update maps are affine, with linear parts
\begin{align*}
\Phi_{\mathrm{HQS}}&=\W R_\rho,\\
\Phi_{\mathrm{DRS}}&=(1-\beta)\cI+\beta(2R_\mu-\cI)\W,
\end{align*}
and constant parts $\rho\W R_\rho\b$ and $2\beta\mu R_\mu\b$, respectively. Under~\eqref{eq:restricted-nullity}, \Cref{lem:mn} gives
$\|\Phi_{\mathrm{HQS}}\|_2<1$ and $q:=\|(2R_\mu-\cI)\W\|_2<1$.
Hence \(\|\Phi_{\mathrm{DRS}}\|_2\leqslant1-\beta+\beta q<1\). Both maps are therefore contractions, so Banach's theorem gives a unique fixed point and global linear convergence for each iteration.

Conversely, if~\eqref{eq:restricted-nullity} fails, choose $0\ne\boldsymbol h\in\cE\cap\ker\A$.
Then $\W\boldsymbol h=R_\tau\boldsymbol h=\boldsymbol h$, so both linear parts fix $\boldsymbol h$.
Neither map can be contractive. \hfill \qed

\emph{Real-valued MRI reconstruction.}
In our MRI implementation, we retain the real part of the complex update.
For real inputs, write $\cT_{\mathbb R}(\x)=\operatorname{Re}(\Tdrs^{\W}(\x))$.
Since taking real parts is nonexpansive, for $\x_1,\x_2\in\mathbb R^n$,
\[
\|\cT_{\mathbb R}(\x_1)-\cT_{\mathbb R}(\x_2)\|_2
\leqslant\|\Phi_{\mathrm{DRS}}\|_2\|\x_1-\x_2\|_2.
\]
Thus the real-projected iteration remains contractive under the same complex-domain restricted nullity condition.
The argument applies to any contractive update followed by the real-part projection.

\section{Implementation and Parameter Selection}

\noindent\textbf{Reconstruction parameters.} Let $\nu$ denote the standard deviation of the measurement noise. For deblurring and superresolution, we found $\sigma_{\rw}=2\nu$ to be a good choice of denoiser noise level during warm-up and used $\sigma=2\nu-(0.02\pm0.01)$ during fixed-reference reconstruction. For Gaussian deblurring and superresolution, we used the same proximal parameter in both phases ($\rho_{\rw}=\rho$). For motion deblurring, we reduced the proximal parameter slightly between phases using a small local grid search. For MRI, the parameters were selected on a separate validation set of $10$ images from the validation split of the same dataset~\cite{goujon2023neural}, with the forward model varied and the measurement noise level held fixed. The proximal parameter was the same in both phases ($\mu_{\rw}=\mu$). Finer grid searches may yield further improvements. For MRI, the proximal step is implemented using $100$ CG iterations or until the tolerance threshold of $10^{-6}$ is reached.

\begin{figure*}[ht]
	\centering
	\newcommand{\imgw}{0.32\linewidth}
	\newcommand{\capbox}[1]{\parbox[t][2.6em][t]{\linewidth}{\centering\footnotesize #1}}
	\begin{minipage}[t]{\imgw}
		\centering
		\includegraphics[width=\linewidth]{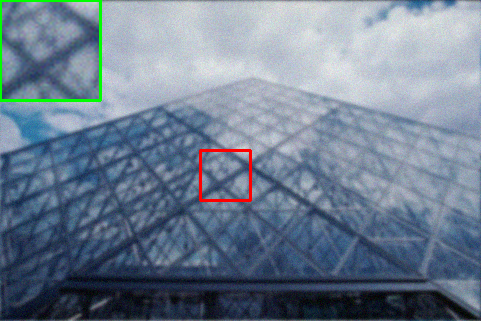}
		\par\noindent
        \capbox{blurry\\$22.11$~dB}\hfill
	\end{minipage}
	\hfill
	\begin{minipage}[t]{\imgw}
		\centering
		\includegraphics[width=\linewidth]{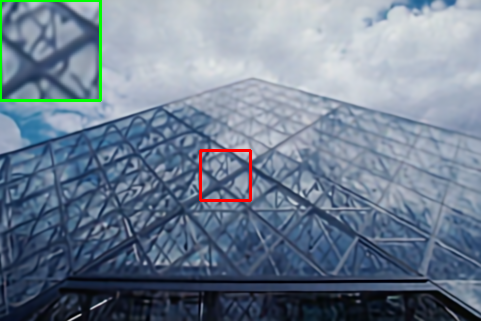}
	\par\noindent\capbox{ProxPnP-$\alpha$PGD\\$24.51$~dB}
	\end{minipage}
	\hfill
	\begin{minipage}[t]{\imgw}
		\centering
		\includegraphics[width=\linewidth]{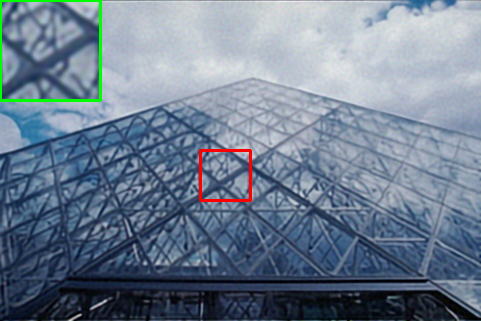}
		\par\noindent
        \capbox{GSPnP-HQS\\$24.39$~dB}
	\end{minipage}
	\hfill
	\begin{minipage}[t]{\imgw}
		\centering
		\includegraphics[width=\linewidth]{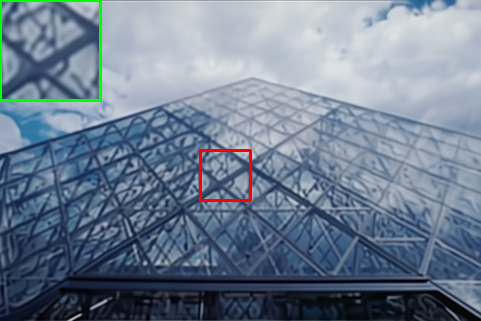}
		\par\noindent
        \capbox{DPIR\\$24.45$~dB}
	\end{minipage}
	\hfill
	\begin{minipage}[t]{\imgw}
		\centering
		\includegraphics[width=\linewidth]{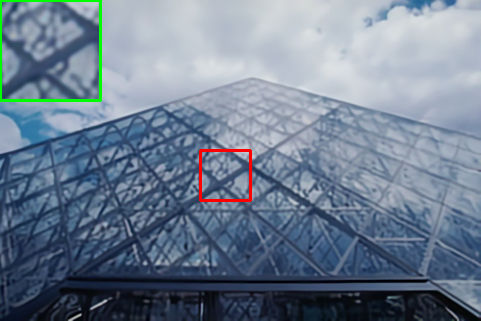}
		\par\noindent
        \capbox{\ssdM{}\\$24.46$~dB}
	\end{minipage}
    \hfill
    \begin{minipage}[t]{\imgw}
		\centering
		\includegraphics[width=\linewidth]{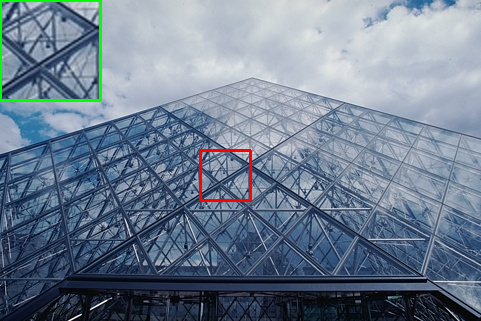}
		\par\noindent
        \capbox{clean}
	\end{minipage}
    \caption{Deblurring of ``dome'' using a $25\times25$ Gaussian kernel with standard deviation $1.6$, at $\nu=0.03$.}
	\label{fig:dome_deblur}
\end{figure*}

\noindent\textbf{Computational benchmarks.}
Training costs are measured on synthetic RGB batches of eight $128\times128$ patches. We time $50$ optimizer steps after $10$ initial untimed steps, including the forward pass, loss computation, backward pass, and Adam update. The deblurring and superresolution denoiser-call benchmarks use synthetic $256\times256$ RGB images. The reported evaluation time and memory refer to denoiser calls during warm-up, when the weights are predicted anew for each reference. GPU memory is reported in GiB.

\noindent\textbf{CUDA implementation.}
We use the \texttt{neural\_shift\_cuda} library (\url{https://github.com/trishitmg/neural_shift_cuda}) to parallelize the shift-based aggregation and its gradients during training and accelerate denoiser evaluation. For both normalizations, the scaled row sums and the filtered image are accumulated together, without forming the operator explicitly. Once the reference and denoiser noise level are fixed, we cache the normalized weights and diagonal correction for subsequent iterations.

\section{Additional Visual Results}

\begin{figure*}[ht]
	\centering
	\newcommand{\imgw}{0.32\linewidth}
	\newcommand{\capbox}[1]{\parbox[t][2.6em][t]{\linewidth}{\centering\footnotesize #1}}
	\begin{minipage}[t]{\imgw}
		\centering
		\includegraphics[width=\linewidth]{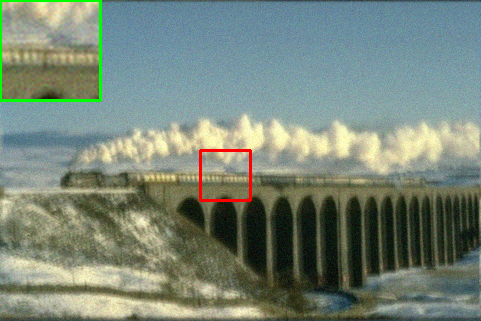}
		\par\noindent
        \capbox{blurry\\$20.45$~dB}\hfill
	\end{minipage}
	\hfill
	\begin{minipage}[t]{\imgw}
		\centering
		\includegraphics[width=\linewidth]{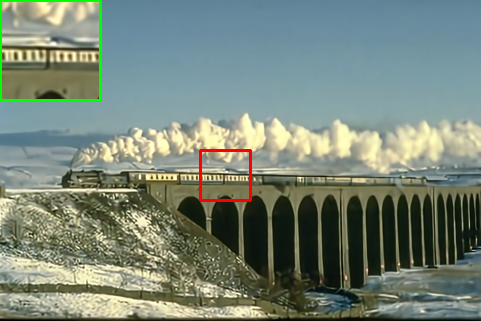}
	\par\noindent
        \capbox{ProxPnP-PGD\\$27.57$~dB}
	\end{minipage}
	\hfill
	\begin{minipage}[t]{\imgw}
		\centering
		\includegraphics[width=\linewidth]{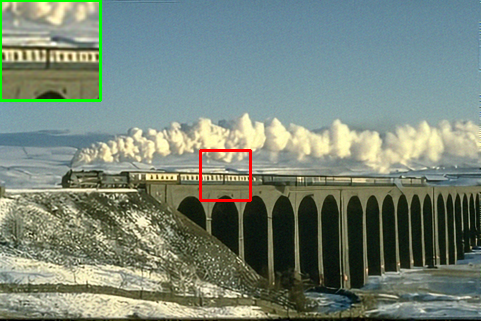}
		\par\noindent
        \capbox{GSPnP-HQS\\$27.50$~dB}
	\end{minipage}
	\hfill
	\begin{minipage}[t]{\imgw}
		\centering
		\includegraphics[width=\linewidth]{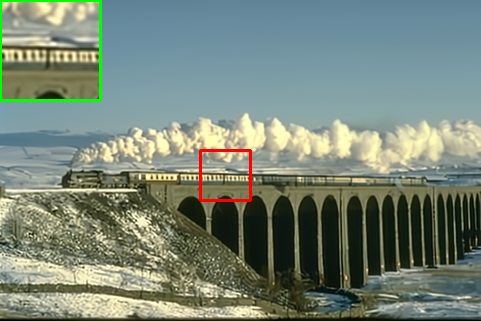}
		\par\noindent\capbox{DPIR\\$27.43$~dB}
	\end{minipage}
	\hfill
    \begin{minipage}[t]{\imgw}
		\centering
		\includegraphics[width=\linewidth]{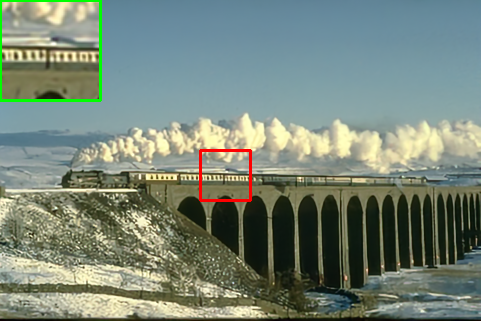}
		\par\noindent
        \capbox{\ssdS{}\\$27.82$~dB}
	\end{minipage}
    \hfill
    \begin{minipage}[t]{\imgw}
		\centering
		\includegraphics[width=\linewidth]{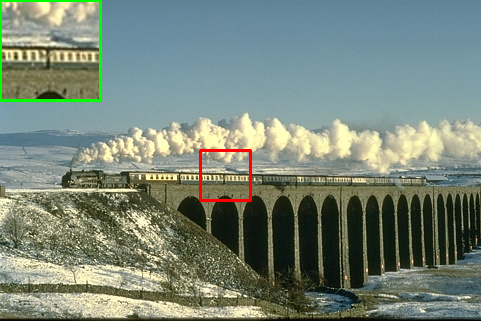}
		\par\noindent
        \capbox{clean}
	\end{minipage}
    \caption{Motion deblurring results on ``train'' image from CBSD68~\cite{bsd500} using kernel 5 at $\nu=0.03$.}
	\label{fig:train_deblur}
\end{figure*}

\begin{figure*}[ht]
    \centering
	\newcommand{\imgw}{0.24\linewidth}
	\newcommand{\capbox}[1]{\parbox[t][2.6em][t]{\linewidth}{\centering\footnotesize #1}}
    \begin{minipage}[t]{\imgw}
        \includegraphics[width=\linewidth]{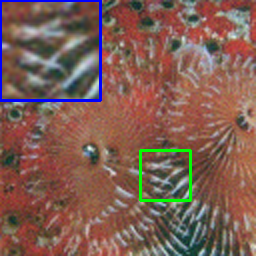}
        \par\noindent
        \capbox{bicubic\\$25.37$~dB}
    \end{minipage} 
    \hfill
    \begin{minipage}[t]{\imgw}
        \includegraphics[width=\linewidth]{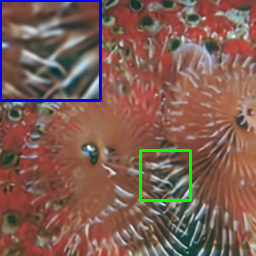}
        \par\noindent
        \capbox{ProxPnP-$\alpha$PGD\\$29.21$~dB}
    \end{minipage}
    \hfill
    \begin{minipage}[t]{\imgw}
        \includegraphics[width=\linewidth]{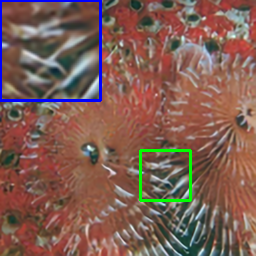}
        \par\noindent
        \capbox{DEAL\\$29.04$~dB}
    \end{minipage}
    \hfill
    \begin{minipage}[t]{\imgw}
        \includegraphics[width=\linewidth]{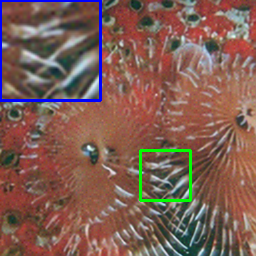}
        \par\noindent
        \capbox{GSPnP-HQS\\$28.40$~dB}
    \end{minipage}
    \hfill
    \begin{minipage}[t]{\imgw}
        \includegraphics[width=\linewidth]{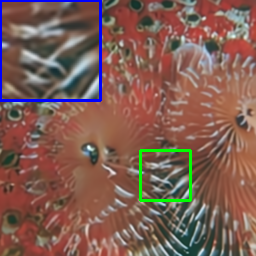}
        \par\noindent
        \capbox{DPIR\\$29.27$~dB}
    \end{minipage}
    \hfill
    \begin{minipage}[t]{\imgw}
        \includegraphics[width=\linewidth]{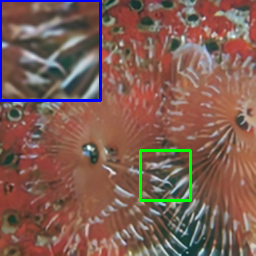}
        \par\noindent
        \capbox{\ssdS{}\\$29.16$~dB}
    \end{minipage}
    \hfill
    \begin{minipage}[t]{\imgw}
        \includegraphics[width=\linewidth]{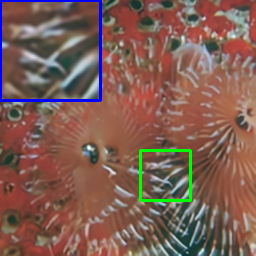}
        \par\noindent
        \capbox{\ssdM{}\\$29.06$~dB}
    \end{minipage}
    \hfill
    \begin{minipage}[t]{\imgw}   \includegraphics[width=\linewidth]{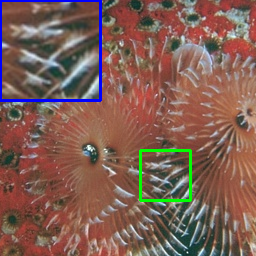}
        \par\noindent
        \capbox{clean}
    \end{minipage}
    \caption{$2\times$ superresolution of ``coral'' image from CBSD68~\cite{bsd500} with kernel 1 and $\nu=0.03$.}
    \label{fig:coral_SR}
\end{figure*}

We provide additional visual results for motion deblurring, Gaussian deblurring, superresolution, and MRI. In the motion-deblurring example in \Cref{fig:train_deblur}, DSG-SSD recovers the repeated arches of the viaduct and the structural details of the train, with slightly higher PSNR than the displayed baselines. The Gaussian-deblurring example in \Cref{fig:dome_deblur} shows comparable recovery of the dome's framework, although fine structures remain less distinct than in the clean image for all methods. For superresolution, \Cref{fig:coral_SR} considers challenging scenes containing dense and irregular textures. The SSDs' reconstructions remain visually competitive, with comparable recovery of the prominent structures and fine textures.

\begin{figure*}[ht]
    \centering
	\newcommand{\imgw}{0.135\linewidth}
	\newcommand{\capbox}[1]{\parbox[t][2.6em][t]{\linewidth}{\centering\footnotesize #1}}
    \begin{minipage}[t]{\imgw}
        \includegraphics[width=\linewidth]{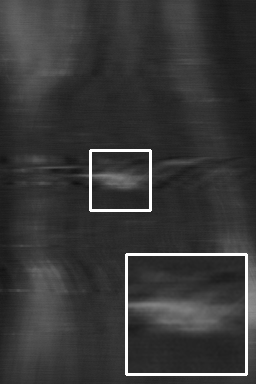}
        \par\noindent
        \capbox{zero-fill $(\Aop^{\adj} y)$ $30.55$~dB}
    \end{minipage}  
    \hfill
    \begin{minipage}[t]{\imgw}
        \includegraphics[width=\linewidth]{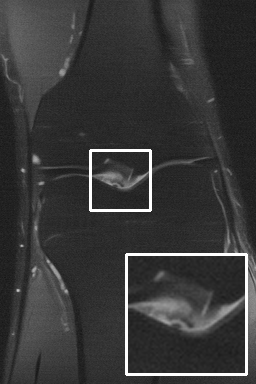}
        \par\noindent
        \capbox{ProxPnP-DRS\\$35.70$~dB}
    \end{minipage}
    \hfill
    \begin{minipage}[t]{\imgw}
        \includegraphics[width=\linewidth]{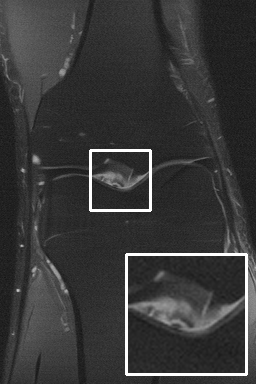}
        \par\noindent
        \capbox{GSPnP-HQS\\$36.27$~dB}
    \end{minipage}
    \hfill
    \begin{minipage}[t]{\imgw}
        \includegraphics[width=\linewidth]{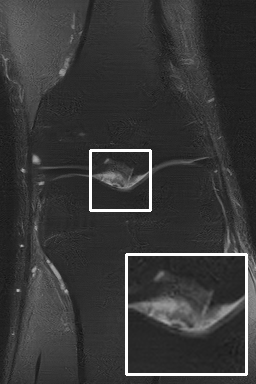}
        \par\noindent
        \capbox{DEAL\\$35.39$~dB}
    \end{minipage}
    \hfill
    \begin{minipage}[t]{\imgw}
        \includegraphics[width=\linewidth]{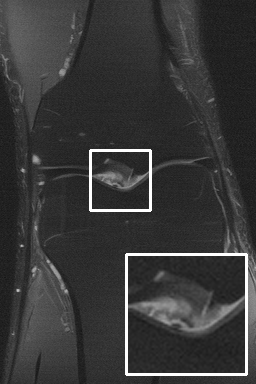}
        \par\noindent
        \capbox{\ssdS{}\\$36.26$~dB}
    \end{minipage}
    \hfill
    \begin{minipage}[t]{\imgw}
        \includegraphics[width=\linewidth]{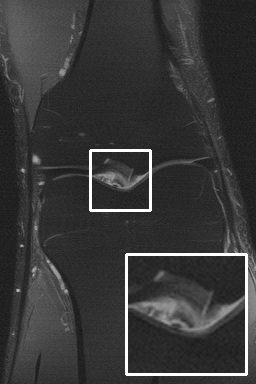}
        \par\noindent
        \capbox{\ssdM{}\\$36.32$~dB}
    \end{minipage}
    \hfill
    \begin{minipage}[t]{\imgw}    
    \includegraphics[width=\linewidth]{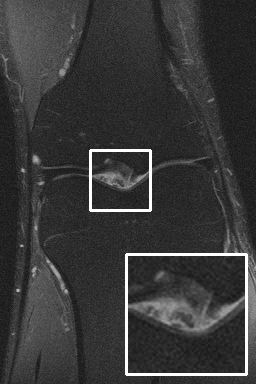}
        \par\noindent
        \capbox{clean}
    \end{minipage}
    \caption{MRI~\cite{goujon2023neural} reconstruction for the 8-fold accelerated multi-coil PDFS setting with $\nu=0.002$.}
    \label{fig:mri_pdfs_mc_8acc}
\end{figure*}

\begin{figure*}[ht]
    \centering
	\newcommand{\imgw}{0.135\linewidth}
	\newcommand{\capbox}[1]{\parbox[t][2.6em][t]{\linewidth}{\centering\footnotesize #1}}
    \begin{minipage}[t]{\imgw}
        \includegraphics[width=\linewidth]{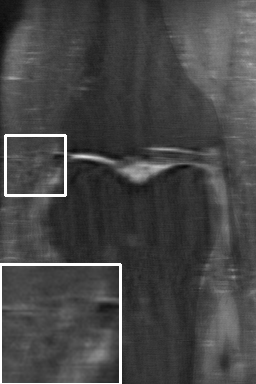}
        \par\noindent
        \capbox{zero-fill $(\Aop^{\adj} y)$ $30.59$~dB}
    \end{minipage}  
    \hfill
    \begin{minipage}[t]{\imgw}
        \includegraphics[width=\linewidth]{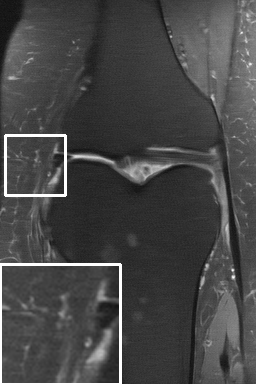}
        \par\noindent
        \capbox{ProxPnP-DRS\\$36.34$~dB}
    \end{minipage}
    \hfill
    \begin{minipage}[t]{\imgw}
        \includegraphics[width=\linewidth]{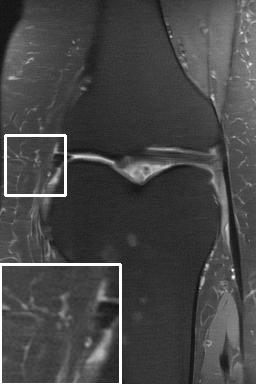}
        \par\noindent
        \capbox{GSPnP-HQS\\$36.25$~dB}
    \end{minipage}
    \hfill
    \begin{minipage}[t]{\imgw}
        \includegraphics[width=\linewidth]{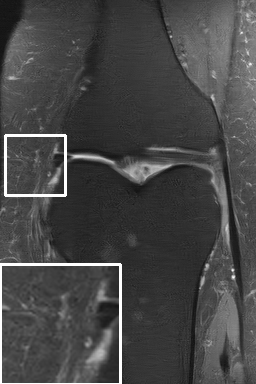}
        \par\noindent
        \capbox{DEAL\\$36.28$~dB}
    \end{minipage}
    \hfill
    \begin{minipage}[t]{\imgw}
        \includegraphics[width=\linewidth]{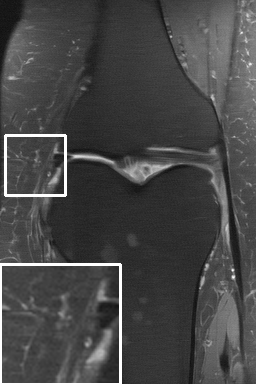}
        \par\noindent
        \capbox{DSG-SSD\\$36.48$~dB}
    \end{minipage}
    \hfill
    \begin{minipage}[t]{\imgw}
        \includegraphics[width=\linewidth]{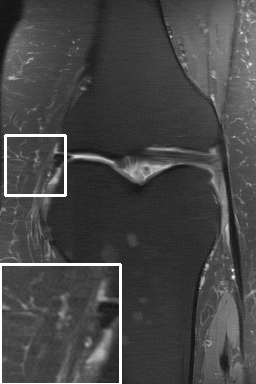}
        \par\noindent
        \capbox{\ssdM{}\\$36.47$~dB}
    \end{minipage}
    \hfill
    \begin{minipage}[t]{\imgw}    
    \includegraphics[width=\linewidth]{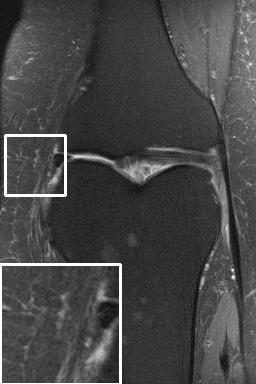}
        \par\noindent
        \capbox{clean}
    \end{minipage}
    \caption{MRI~\cite{goujon2023neural} reconstruction for 4-fold accelerated single-coil PDFS with $\nu=0.002$.}
    \label{fig:mri_pdfs_sc_4acc}
\end{figure*}

The MRI examples in \Cref{fig:mri_pdfs_mc_8acc,fig:mri_pdfs_sc_4acc} cover both single- and multi-coil acquisitions. The SSDs reduce the artifacts present in the zero-filled reconstructions while retaining the anatomical boundaries visible in the highlighted regions. The competing methods produce broadly similar reconstructions, with the SSDs attaining modestly higher PSNR in these examples. These comparisons support the quantitative results across structures or acquisition settings.

\section*{Acknowledgements}
\noindent A. Sinha was supported by the Government of India through the Prime Minister Research Fellowship (PMRF) TF/PMRF22-5534. K. N. Chaudhury and T. Mukherjee were supported by the Government of India through grant ANRF/ARG/2025/00696/ENS. The authors thank the Kotak IISc AI-ML Centre for providing GPU resources.
\bibliographystyle{IEEEtran}
\bibliography{refs}
\end{document}